\documentclass[journal,10pt]{IEEEtran}
\usepackage{amsmath,amssymb,bm,amsthm,booktabs,array,graphicx,multirow}
\usepackage{cite}
\usepackage{placeins}
\AtBeginDocument{}
\usepackage{tikz}
\usetikzlibrary{arrows.meta,calc,decorations.pathreplacing,shapes.geometric,intersections}
\usepackage[hidelinks]{hyperref}
\definecolor{cblue}{HTML}{0072B2}
\definecolor{corange}{HTML}{D55E00}
\tikzset{
 vsafig/.style={font=\fontsize{8}{9}\selectfont,>={Latex[length=4pt,width=3pt]}},
 tx/.style={star,star points=5,star point ratio=2.3,draw=black,fill=gray!25,line width=0.4pt,inner sep=1.3pt},
 imsrc/.style={circle,draw=black,fill=black,inner sep=1.3pt},
 estvs/.style={diamond,draw=black,fill=#1,line width=0.4pt,inner sep=1.5pt},
 acq/.style={draw=gray!60,fill=cblue!25,line width=0.25pt},
 una/.style={draw=gray!60,fill=white,line width=0.25pt},
 query/.style={draw=black,fill=white,line width=0.8pt},
 anch/.style={draw=black,fill=cblue!35,line width=0.4pt},
 grid/.style={draw=gray!30,line width=0.25pt},
 cons/.style={line width=0.4pt,densely dashed},
 main/.style={line width=0.6pt}
}
\newcommand{\vct}[1]{\bm{#1}}
\newcommand{\HH}{\mathrm H}
\newcommand{\T}{\mathsf T}
\newcommand{\tr}{\operatorname{tr}}
\newcommand{\Real}{\mathbb R}
\newcommand{\Sphere}{\mathbb S^2}
\newcommand{\calA}{\mathcal A}
\newcommand{\calT}{\mathcal T}
\newcommand{\calV}{\mathcal V}
\newcommand{\calU}{\mathcal U}

\newtheorem{proposition}{Proposition}

\title{Image-Source-Based Virtual Scatterer Modeling for Angular Channel Knowledge Map Construction}
\author{Zixiang~Ren,~\IEEEmembership{Member,~IEEE,} Haoming~Ma,~\IEEEmembership{Graduate~Student~Member,~IEEE,} Ziqi~Ye, and~Rui~Zhang,~\IEEEmembership{Fellow,~IEEE}%
\thanks{(Corresponding author: Rui Zhang.)}%
\thanks{Z. Ren and R. Zhang are with the Department of Electrical and Computer Engineering, National University of Singapore, Singapore 117583 (e-mail: zixiang\_ren@nus.edu.sg; elezhang@nus.edu.sg).}%
\thanks{H. Ma is with the School of Science and Engineering, Shenzhen Future Network of Intelligence Institute (FNii-Shenzhen), and Guangdong Provincial Key Laboratory of Future Networks of Intelligence, The Chinese University of Hong Kong, Shenzhen, Guangdong 518172, China (e-mail: hmma@std.uestc.edu.cn).}%
\thanks{Z. Ye is with the College of Information Science and Electronic Engineering, Zhejiang University, Hangzhou 310027, China (e-mail: yeziqi@zju.edu.cn).}}
\newcommand{\vsadisplayspacing}{%
 \setlength{\abovedisplayskip}{3.5pt plus 1pt minus 1pt}%
 \setlength{\belowdisplayskip}{3.5pt plus 1pt minus 1pt}%
 \setlength{\abovedisplayshortskip}{0pt plus 1pt}%
 \setlength{\belowdisplayshortskip}{3.5pt plus 1pt minus 1pt}%
 \setlength{\jot}{2pt}}
\AddToHook{env/equation/begin}{\vsadisplayspacing}
\AddToHook{env/align/begin}{\vsadisplayspacing}
\makeatletter
\renewcommand{\section}{\@startsection{section}{1}{\z@}{2ex plus .5ex minus .5ex}{.7ex plus .3ex}{\normalfont\normalsize\centering\scshape}}
\renewcommand{\subsection}{\@startsection{subsection}{2}{\z@}{2ex plus .5ex minus .5ex}{.7ex plus .3ex}{\normalfont\normalsize\itshape}}
\makeatother
\begin{document}
\maketitle

\begin{abstract}
An angular channel knowledge map (CKM) enables training-free beam alignment by providing the angular power spectrum (APS) throughout the region of interest. However, constructing such a map by measuring the APS at every location incurs substantial beam-sweeping overhead. In this paper, we study angular CKM construction from APS measurements at a small number of locations. Different from conventional spatial interpolation, we construct the map based on the image-source model of reflected paths. Specifically, a reflected path of any order can be modeled as a direct path from the mirror image of the transmitter across the reflecting surfaces, referred to as the image source. After compensating for the distance-dependent path loss, its power is constant along each visible ray from this image source. Based on this property, we use a set of virtual scatterers (VSs) to model the image sources and estimate their locations and directional coefficients from the measurements. We then develop a virtual-scatterer atlas (VSA) that predicts the APS by extending the directional coefficients along the rays from the VSs. The VSA covers the region by overlapping local maps, each described by the transmitter and a certain number of VSs. Furthermore, we analyze the identifiability of the VS depth and the coefficient extension error, which guide the design of the estimation algorithm. Finally, ray-tracing-based simulation results show that the proposed VSA achieves higher APS structural similarity than interpolation and a Gaussian-splatting radiance field, especially with limited measurements. Moreover, the VSA achieves lower beam loss than interpolation and requires much less storage.
\end{abstract}


\section{Introduction}
\IEEEPARstart{C}{hannel} knowledge map (CKM) has emerged as a promising enabler of environment-aware wireless communications~\cite{zeng2021toward,zeng2024tutorial,ren2026construction}. A CKM is a site-specific database that stores channel knowledge indexed by the transmitter (Tx) and/or receiver locations. As such, it reduces or even eliminates the need for real-time channel training. Among various CKMs, the channel gain map (CGM) stores the scalar channel gain at each location and has been widely used in resource allocation, coverage analysis, and trajectory design~\cite{bi2019engineering,zhang2021radiomap,li2024predictive,romero2024aerial}. However, the CGM lacks the directional information required to align the narrow beams of large antenna arrays. An angular CKM provides this information by storing the angular power spectrum (APS) at each location, enabling training-free beam alignment~\cite{wu2021beam,wu2022hybrid,dai2024prototype}, beam prediction~\cite{guo2025neural,wang2026radiodiff}, and antenna placement~\cite{yan2026movable}.

Despite these benefits, constructing an angular CKM is costly because measuring the APS at each location requires beam sweeping. This calls for predicting the APS at unmeasured locations from sparse measurements. Such prediction is more challenging than channel gain prediction because the angles of arrival (AoAs) of the dominant paths shift with the receiver location. Existing methods for this construction problem can be grouped into four broad classes. The first class exploits spatial correlation among measurements to interpolate or complete a map. Examples include inverse distance weighting (IDW), radial basis function (RBF) interpolation, Kriging~\cite{rasmussen2006gaussian,romero2022radiomap}, and matrix/tensor completion~\cite{chouvardas2016coverage,sun2022propagation}. These methods are simple to implement and require no prior environment information. For angular CKMs, interpolating the power of each beam separately does not explicitly model how the path AoAs change with location. This can produce overly broad or additional peaks in the predicted APS, especially when measurements are sparse.

Different from spatial interpolation, the second class uses the geometry and material properties of the environment to model propagation and construct the map. Representative methods include ray tracing (RT)~\cite{yun2015raytracing,zhang2024raytracing,hoydis2023sionna}, measurement-based calibration of RT~\cite{ying2026sparc}, and map reconstruction using environment semantics and materials~\cite{liu2023semantics,zhu2026material}. Thus, these methods explicitly account for the AoAs of individual propagation paths. However, accurate environment information is often unavailable or costly to acquire. Moreover, errors in the environment model limit prediction accuracy.

As a data-driven alternative, the third class learns the map from environment information and/or sparse measurements using deep neural networks, such as convolutional neural networks~\cite{levie2021radiounet,teganya2022deep,shrestha2022deep} and generative diffusion models~\cite{wang2025radiodiff,fu2025ckmdiff}. These methods have also been extended from channel gains to beam-level maps~\cite{zhao2026beamckmdiff,wang2026radiodiff} and spatial correlation maps~\cite{chen2026correlation}. They can achieve high prediction accuracy when the target scene is similar to those in the training data. However, offline training typically requires a large amount of data from multiple scenes. Many methods also use building maps as input. Moreover, these methods generally do not explicitly relate the predicted APS to individual propagation paths.

To avoid offline training on other scenes, the fourth class learns a radio-frequency (RF) radiance field directly from measurements in the scene. It represents the field across locations and directions using neural networks such as NeRF$^2$ and its variants~\cite{zhao2023nerf2,lu2024newrf,zhou2026f4ckm} or spatial Gaussian functions~\cite{wen2025wrfgs,wen2025wrfgsplus,liu2025swiftwrf,zhou2025biwgs,chen2026dynamic,yang2026rxgs,bjorndahl2026propsplat}. These methods require no explicit scene model, and some incorporate propagation physics. However, their general field representations typically involve a large number of parameters and require highly dense measurements~\cite{zhao2023nerf2,wen2025wrfgs}, leading to high training and storage costs.

A compact alternative is the \emph{virtual scatterer} (VS) model, which describes the channel using a few effective point sources estimated from on-site measurements~\cite{sun2025scatterer,sun2026channel}. Each VS has a location and a coefficient that describes its contribution at the receiver. Existing VS-based CGM methods estimate these quantities from sparse gain measurements and progressively add sources to balance complexity and accuracy~\cite{sun2025scatterer,sun2026channel}. Related point-source models are also used in multipath-assisted localization and simultaneous localization and mapping. Specifically, these methods use the image source of the Tx across a reflecting surface as a virtual anchor for the corresponding reflected path. The location of this virtual anchor is estimated from resolved path delays and angles~\cite{leitinger2015evaluation,witrisal2016high,leitinger2019bp}. However, the CGM methods predict scalar gains, while the localization methods use path-resolved measurements.

Despite the above advancements, constructing an angular CKM from sparse on-site APS measurements using a compact model remains an open challenge. In particular, the model should require no scene model, cross-scene offline training, or path-resolved measurements. To tackle this problem, we consider representing the angular CKM by a set of VSs. However, three main challenges need to be addressed. First, the model needs to capture the AoA changes with receiver location. This requires an explicit relation between the propagation geometry and the APS. Second, the VS directional coefficients can be estimated only at the measured locations. Extending these coefficients to unmeasured locations is difficult, since the received power changes abruptly across the edges of reflecting surfaces. Third, estimating the VS locations from sparse APS measurements is difficult. This is because the APS at each location mainly reveals the source directions and provides little information about the source distances. To address these challenges, we predict the path AoAs from the VS geometry and extend the directional coefficients along the rays from the VSs within local maps. Furthermore, we estimate the VS locations by exploiting the angular parallax between measured locations. The main contributions of this paper are summarized as follows.
\begin{itemize}
\item First, we formulate the angular CKM construction problem based on the voxel-averaged APS and gain measured by a known finite array. In this formulation, a reflected path of any order is equivalent to a direct path from an image source of the Tx, and thus its directional coefficient is constant along each visible ray from the image source. We refer to this property as ray invariance. Based on this property, we use a set of VSs to model the image sources and estimate their locations and directional coefficients from the measurements. We then develop a virtual-scatterer atlas (VSA) that combines overlapping local maps, each described by the Tx and a certain number of VSs. Since the unit responses of the VSA account for the source geometry, voxel averaging, and array beam patterns, the VSA explicitly captures the AoA changes with receiver location.
\item Second, to predict the directional coefficients at unmeasured locations, we propose a ray-guided coefficient extension based on ray invariance. Since sparse measurements rarely lie on the target ray, we predict the coefficient at an unmeasured location by averaging the coefficients estimated at measured locations over nearby rays.
\item Third, we characterize the identifiability of the VS depth and derive a bound on the coefficient extension error. Guided by these results, we develop an algorithm for VSA estimation. Specifically, the algorithm first proposes VS locations using angular parallax and initializes the coefficients by convex optimization. It then jointly refines the model parameters using a leave-one-out loss and finally selects the model structure based on validation data.
\item Finally, to verify the effectiveness of the proposed VSA, we provide ray-tracing-based simulation results for an indoor and an outdoor scene with three Tx positions each. The results show that the VSA achieves higher APS structural similarity than interpolation and a Gaussian-splatting radiance field, particularly with limited measurements. Moreover, the VSA achieves lower beam loss than interpolation and requires much less storage.
\end{itemize}

The rest of this paper is organized as follows. Section~\ref{sec:model} presents the system model and formulates the angular CKM construction problem based on the VSA. Section~\ref{sec:extension} models the directional coefficients at unacquired locations by ray-guided coefficient extension. Section~\ref{sec:analysis} analyzes the identifiability of the VS depth and the coefficient extension error. Section~\ref{sec:algorithm} develops the VSA fitting and model selection algorithm. Section~\ref{sec:simulation} provides simulation results, and Section~\ref{sec:conclusion} concludes this paper.

\emph{Notation:} Scalars, vectors, and matrices are denoted by italic, boldface lowercase, and boldface uppercase letters, respectively. $[\vct a]_n$ denotes the $n$th entry of a vector. $(\cdot)^\T$, $(\cdot)^\HH$, $(\cdot)^*$, $\|\cdot\|$, and $\tr(\cdot)$ denote transpose, Hermitian transpose, complex conjugate, Euclidean norm, and trace, respectively. $\jmath=\sqrt{-1}$; $\Real$ and $\mathbb C$ are the real and complex number fields, $\Real_+$ is the set of nonnegative reals, and $\Sphere$ is the unit sphere in $\Real^3$. $|z|$ is the modulus of a scalar, while $|\mathcal S|$ is the cardinality of a set. $\mathbf1\{\cdot\}$, ${\rm Re}\{\cdot\}$, $\mathbb E[\cdot]$, and $\times$ denote the indicator, real part, expectation, and vector cross product. $\arg\min$ returns a minimizing argument, and $O(\cdot)$ denotes asymptotic order.

\section{System Model and Problem Formulation}\label{sec:model}
In this section, we first describe the voxel-averaged APS and gain measured by a receiver with a known array. Then, we present the VSA model and formulate the angular CKM construction problem.

\subsection{Voxel-Averaged APS and Gain}
\begin{figure}[t]\centering
\resizebox{\columnwidth}{!}{\begin{tikzpicture}[x=1cm,y=1cm,vsafig]
 \fill[gray!18] (-0.12,-0.25) rectangle (0,3.75);
 \draw[line width=1.6pt] (0,1.4)--(0,3.0);
 \node[anchor=east] at (-0.15,1.55) {facet};
 \foreach \i in {0,...,6}{\foreach \j in {0,...,3}{
  \pgfmathtruncatemacro{\a}{mod(\i*5+\j*3,4)==0 ? 1 : 0}
  \ifnum\a=1 \path[acq] (1.0+\i*0.42,\j*0.42) rectangle ++(0.42,0.42);
  \else \path[una] (1.0+\i*0.42,\j*0.42) rectangle ++(0.42,0.42);\fi}}
 \coordinate (S) at (-1.1,3.2); \coordinate (T) at (1.1,3.2);
 \coordinate (X) at (2.89,0.63);
 \path[name path=mirror] (0,-0.25)--(0,3.75);
 \path[name path=imageRay] (S)--(X);
 \path[name intersections={of=mirror and imageRay,by=P}];
 \draw[cons,gray!60!black] (S)--(P);
 \draw[dotted,gray!60!black,line width=0.4pt] (S)--(T);
 \draw[main,->,corange] (T)--(P)--(X);
 \draw[main,->,black!70] (T)--(X);
 \node[corange,anchor=north east] at (1.05,1.62) {reflection};
 \node[black!70,anchor=west] at (2.15,2.05) {LoS};
 \draw[query,fill=cblue!25] (2.68,0.42) rectangle ++(0.42,0.42);
 \foreach \a/\b in {0.08/0.10,0.30/0.07,0.16/0.25,0.33/0.31,0.07/0.33}{\fill (2.68+\a,0.42+\b) circle (0.55pt);}
 \coordinate (sp) at (3.01,0.73);
 \coordinate (Z) at (5.55,1.8);
 \draw[gray!60!black,line width=0.3pt] (sp)--($(Z)+(-0.66,-0.12)$);
 \draw[line width=0.5pt] (Z) circle (0.65);
 \foreach \ang in {15,55,95,135,175,215,255,295,335}{\draw[cblue,line width=0.35pt,->] ($(Z)+(\ang:0.25)$)--($(Z)+(\ang:0.58)$);}
 \foreach \x in {-1,0,1}{\foreach \y in {-1,0,1}{\fill ($(Z)+(0.08*\x,0.08*\y)$) circle (0.55pt);}}
 \node[align=center,anchor=north] at ($(Z)+(0,-0.7)$) {array at $\vct x_{im}$:\\$N$ elements, $Q$ beams};
 \node[anchor=north] (mlab) at (3.35,-0.05) {$M$ sample points};
 \draw[gray!60!black,line width=0.3pt] (mlab.north)--(2.95,0.5);
 \node[tx] at (T) {}; \node[anchor=south] at ($(T)+(0,0.1)$) {Tx $\vct t$};
 \node[imsrc] at (S) {}; \node[anchor=south] at ($(S)+(0,0.1)$) {image source $\vct s_\ell$};
 \path[acq] (-1.6,0.5) rectangle ++(0.24,0.24); \node[anchor=west] at (-1.32,0.62) {acquired voxel};
 \path[una] (-1.6,0.1) rectangle ++(0.24,0.24); \node[anchor=west] at (-1.32,0.22) {unacquired voxel};
\end{tikzpicture}}
\caption{Voxel-averaged APS acquisition: the receiver scans $Q$ beams with an $N$-element array at $M$ sample points $\vct x_{im}$ of each acquired voxel. Besides the line-of-sight (LoS) path, a path reflected by a planar facet arrives as if emitted from the Tx image source $\vct s_\ell$.}
\label{fig:system}
\end{figure}
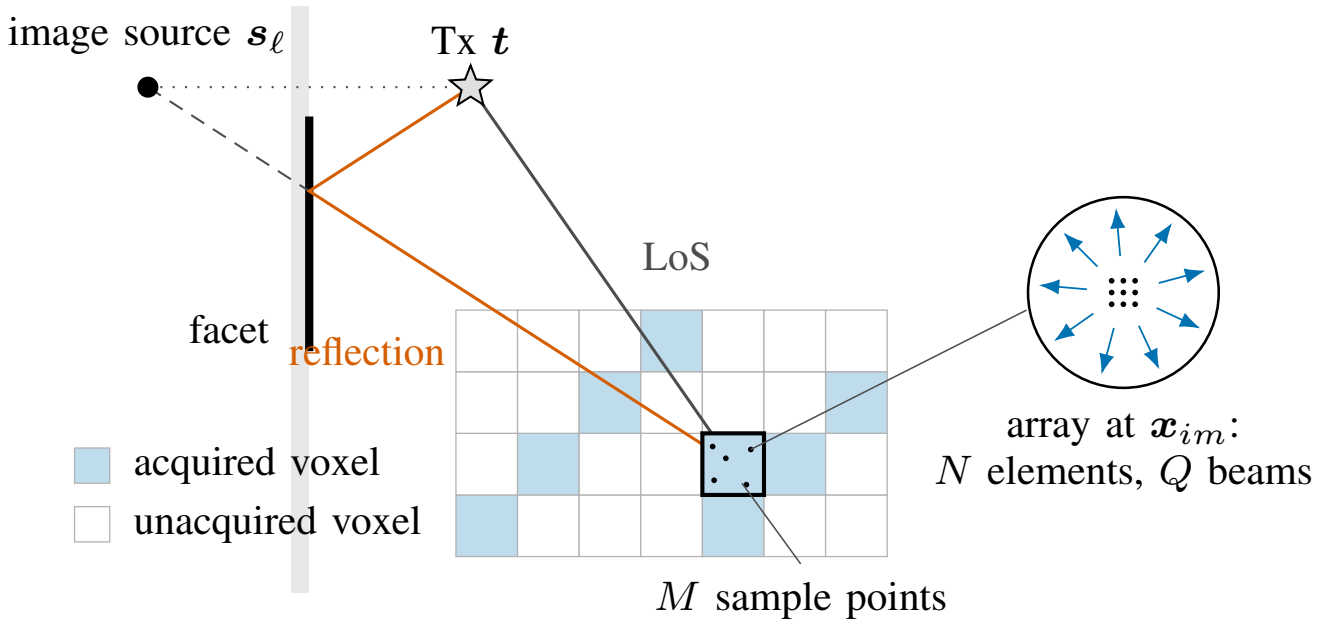

As shown in Fig.~\ref{fig:system}, consider a Tx at known location $\vct t\in\Real^3$ with a fixed antenna pattern and a receiver at $\vct x\in\Real^3$ with an $N$-element array. Let $\vct r_n$ denote the position of element $n$ relative to the array center, and let $\lambda$ denote the wavelength. For a unit arrival direction $\vct u\in\Sphere$ pointing towards the source, the steering vector $\vct a(\vct u)\in\mathbb C^N$ has entries $[\vct a(\vct u)]_n=e^{\jmath2\pi\vct r_n^\T\vct u/\lambda}$. Let $\ell$ index propagation paths with complex gains $b_\ell(\vct x)$ and arrival directions $\vct u_\ell(\vct x)$. Under the narrowband and planar-wavefront assumptions, the channel vector is given by
\begin{equation}
 \vct h(\vct x)=\sum_{\ell}b_\ell(\vct x)\,\vct a\big(\vct u_\ell(\vct x)\big),
 \label{eq:channel}
\end{equation}
where $b_\ell(\vct x)$ includes the propagation phase, and the paths and their variation with $\vct x$ are determined by the unknown environment.

Since the channel varies at the wavelength scale, we define each map entry as an average over a small spatial region. Divide the region into $I$ box-shaped voxels with centers $\{\vct x_i\}_{i=1}^I$. In voxel $i$, let $\{\vct x_{im}\}_{m=1}^M$ denote $M$ receiver positions drawn uniformly at random, which are fixed before the acquisition and known to the map constructor. Define the sample channel covariance as $\vct\Sigma_i=M^{-1}\sum_{m=1}^M\vct h(\vct x_{im})\vct h(\vct x_{im})^\HH$. The receiver scans $Q$ beams with directions $\{\vct v_q\}_{q=1}^Q$ and beamformers $\vct a(\vct v_q)/N$. The APS $\vct p_i\in\Real^Q$ and channel gain $G_i$ are given by
\begin{align}
 [\vct p_i]_q&=\frac{\vct a(\vct v_q)^\HH\vct\Sigma_i\vct a(\vct v_q)}{N^2}=\frac1M\sum_{m=1}^M\Big|\frac{\vct a(\vct v_q)^\HH\vct h(\vct x_{im})}{N}\Big|^2,\label{eq:aps}\\
 G_i&=\frac{\tr(\vct\Sigma_i)}{N}=\frac1{MN}\sum_{m=1}^M\|\vct h(\vct x_{im})\|^2.\label{eq:gain}
\end{align}

Substituting \eqref{eq:channel} into \eqref{eq:aps} and expanding the squared magnitude gives
\begin{align}
 [\vct p_i]_q
 &=\frac1{MN^2}\sum_{m=1}^M\sum_\ell|b_\ell(\vct x_{im})|^2\big|\vct a(\vct v_q)^\HH\vct a(\vct u_\ell(\vct x_{im}))\big|^2\nonumber\\
 &\quad+\frac2{MN^2}\,{\rm Re}\Big\{\sum_{m=1}^M\sum_{\ell<\ell'}b_\ell(\vct x_{im})b_{\ell'}^*(\vct x_{im})\nonumber\\
 &\qquad\times\vct a(\vct v_q)^\HH\vct a(\vct u_\ell(\vct x_{im}))\,\vct a(\vct u_{\ell'}(\vct x_{im}))^\HH\vct a(\vct v_q)\Big\}.
 \label{eq:aps-decomposition}
\end{align}
The first term sums the individual path powers, and the second term contains the coherent cross terms between distinct paths. Expanding \eqref{eq:gain} gives the same decomposition for the gain.

Voxel averaging reduces the coherent cross terms through phase cancellation. Consider two paths $\ell\ne\ell'$ with constant AoAs and magnitudes within voxel $i$ under the local plane-wave model. Let $\vct\xi_{\ell\ell'}=(\vct u_\ell(\vct x_i)-\vct u_{\ell'}(\vct x_i))/\lambda$ denote their spatial-frequency difference. To quantify phase cancellation across the sample points, define the phase average
\begin{equation}
 \chi_{i,\ell\ell'}=\frac1M\sum_{m=1}^M e^{\jmath2\pi\vct\xi_{\ell\ell'}^\T(\vct x_{im}-\vct x_i)}.
 \label{eq:phase-average}
\end{equation}
The averaged gain product in \eqref{eq:aps-decomposition} is given by
\begin{equation}
 \frac1M\sum_{m=1}^M b_\ell(\vct x_{im})b_{\ell'}^*(\vct x_{im})
 =b_\ell(\vct x_i)b_{\ell'}^*(\vct x_i)\,\chi_{i,\ell\ell'}.
 \label{eq:path-cross-product}
\end{equation}
The beam factors are constant under these assumptions. Since $|\vct a(\vct v_q)^\HH\vct a(\vct u)|\le N$, the magnitude of each pair's coherent contribution is at most $2|b_\ell(\vct x_i)b_{\ell'}^*(\vct x_i)|\,|\chi_{i,\ell\ell'}|$.

Let $L_d^{\rm vox}$ and $\xi_{\ell\ell',d}$ denote the voxel side lengths and the components of $\vct\xi_{\ell\ell'}$ along the voxel edges, respectively, for $d=1,2,3$. Define ${\rm sinc}(z)=\sin(\pi z)/(\pi z)$, with its continuous value at zero.
\begin{proposition}\label{prop:cross}
Suppose that the sample points $\{\vct x_{im}\}_{m=1}^M$ are independent and uniformly distributed in voxel $i$. Then, the mean and second moment of $\chi_{i,\ell\ell'}$ are given by
\begin{align}
 \mathbb E[\chi_{i,\ell\ell'}]&=\prod_{d=1}^3{\rm sinc}(L_d^{\rm vox}\xi_{\ell\ell',d}),\label{eq:chi-mean}\\
 \mathbb E|\chi_{i,\ell\ell'}|^2&=|\mathbb E[\chi_{i,\ell\ell'}]|^2+\frac{1-|\mathbb E[\chi_{i,\ell\ell'}]|^2}{M}.
 \label{eq:chi}
\end{align}
\end{proposition}
\begin{proof}
See Appendix~\ref{app:cross}.
\end{proof}
Proposition~\ref{prop:cross} shows that the mean phase average is small when $L_d^{\rm vox}|\xi_{\ell\ell',d}|\gtrsim1$ along a voxel axis, where the relative phase varies by about one period or more across the voxel. The sampling variance decreases as $1/M$. Thus, for sufficiently large $M$, we neglect the coherent cross terms in \eqref{eq:aps-decomposition} and approximate the APS and gain by sums of individual path powers.

We stack the APS and gain into $\vct y_i=[\vct p_i^\T,G_i]^\T\in\Real^{Q+1}$, referred to as the \emph{label} of voxel $i$. The labels are measured at a small subset $\calA\subset\{1,\ldots,I\}$ of \emph{acquired} voxels. Let $\calU$ denote the remaining \emph{unacquired} voxels and $\beta=|\calA|/I$ the acquisition ratio. To assess prediction at locations not used for fitting, we split the acquired voxels into a \emph{fitting} set $\calT$ and a \emph{validation} set $\calV$, with $\calA=\calT\cup\calV$ and $\calT\cap\calV=\emptyset$. We fit the model on $\calT$ and select it using $\calV$.

\subsection{Virtual-Scatterer Atlas Model}\label{sec:vsa}
As shown in Fig.~\ref{fig:system}, the reflected path is equivalent to a direct path from an image of the Tx across the reflecting surface~\cite{allen1979image}. The reflection point and incidence angle remain fixed along each visible ray from this image source. Thus, after compensating for the distance-dependent path loss, the path power is unchanged along this ray. We refer to this property as \emph{ray invariance}. The finite reflecting surface limits the region reached by this path. This suggests describing the map by a few effective point sources and their directional coefficients.

Based on this intuition, we propose a virtual-scatterer atlas (VSA) that combines overlapping local maps, referred to as \emph{patches}. Let $J$ and $K$ denote the number of patches and the number of point-source components per patch, indexed by $j$ and $k$, respectively. Component $(j,k)$ has location $\vct s_{jk}$, with $\vct s_{j1}=\vct t$ for the known Tx. The remaining components are the VSs, which model the image sources and are estimated from the fitting labels. Let $\varpi_j(\vct x_i)$ be a nonnegative, normalized patch weight and $\alpha_{jk}(\vct x_i)\ge0$ the \emph{directional coefficient} of component $(j,k)$ at the voxel center. Let $\vct\phi_{ijk}\in\Real_+^{Q+1}$ be its \emph{unit response}, defined as the label produced by unit power at the reference distance. Neglecting the coherent cross terms, the predicted label is given by
\begin{equation}
 \widehat{\vct y}_i=\sum_{j=1}^J\varpi_j(\vct x_i)\sum_{k=1}^K\alpha_{jk}(\vct x_i)\,\vct\phi_{ijk},
 \label{eq:vsa}
\end{equation}
where the inner sum is the local prediction $\widehat{\vct y}_i^{(j)}$ of patch $j$ and the outer sum averages the local predictions.

\textit{Patches:}
Each patch uses a small set of VSs to represent the propagation paths visible in its local region. Specifically, patch $j$ is a ball with center $\vct c_j$ and radius $R_j$. Every voxel center lies strictly inside at least one patch. The patch centers and radii are fixed before VSA fitting.

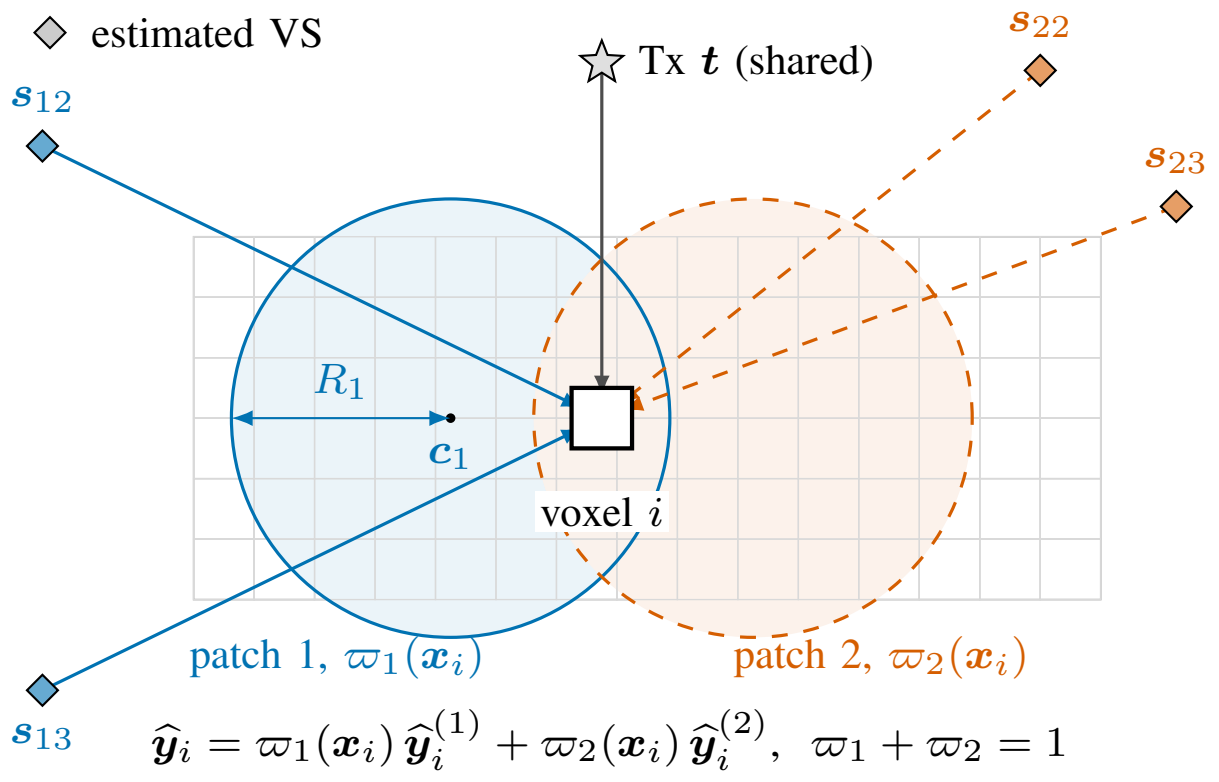
\begin{figure}[t]\centering
\begin{tikzpicture}[x=1cm,y=1cm,vsafig]
 \foreach \i in {0,...,14}{\foreach \j in {0,...,5}{\path[grid] (\i*0.4,\j*0.4) rectangle ++(0.4,0.4);}}
 \draw[gray!55,line width=0.3pt] (0,0) rectangle (6,2.4);
 \fill[cblue!8] (1.7,1.2) circle (1.45);
 \fill[corange!8] (3.7,1.2) circle (1.45);
 \begin{scope}\clip (1.7,1.2) circle (1.45); \fill[cblue!8!corange!8] (3.7,1.2) circle (1.45);\end{scope}
 \foreach \i in {0,...,14}{\foreach \j in {0,...,5}{\path[grid] (\i*0.4,\j*0.4) rectangle ++(0.4,0.4);}}
 \draw[cblue,line width=0.6pt] (1.7,1.2) circle (1.45);
 \draw[corange,line width=0.6pt,dashed] (3.7,1.2) circle (1.45);
 \coordinate (T) at (2.7,3.55); \coordinate (Xi) at (2.7,1.2);
 \coordinate (a2) at (-1.0,3.0); \coordinate (a3) at (-1.0,-0.6);
 \coordinate (b2) at (5.6,3.5); \coordinate (b3) at (6.5,2.6);
 \foreach \p in {a2,a3}{\draw[cblue,main,->,shorten >=4pt] (\p)--(Xi);}
 \foreach \p in {b2,b3}{\draw[corange,main,->,dashed,shorten >=4pt] (\p)--(Xi);}
 \draw[black!70,main,->,shorten >=4pt] (T)--(Xi);
 \fill[black] (1.7,1.2) circle (0.9pt);
 \draw[<->,cblue,line width=0.4pt] (1.7,1.2)--(0.25,1.2) node[midway,above] {$R_1$};
 \node[cblue,anchor=north] at (1.7,1.15) {$\vct c_1$};
 \draw[query] ($(Xi)+(-0.2,-0.2)$) rectangle ++(0.4,0.4);
 \node[anchor=north,fill=white,inner sep=1pt] at (2.7,0.72) {voxel $i$};
 \node[cblue,anchor=north] at (0.95,-0.12) {patch 1, $\varpi_1(\vct x_i)$};
 \node[corange,anchor=north] at (4.55,-0.12) {patch 2, $\varpi_2(\vct x_i)$};
 \node[anchor=north] at (2.75,-0.6) {$\widehat{\vct y}_i=\varpi_1(\vct x_i)\,\widehat{\vct y}_i^{(1)}+\varpi_2(\vct x_i)\,\widehat{\vct y}_i^{(2)}$, \ $\varpi_1+\varpi_2=1$};
 \node[tx] at (T) {}; \node[anchor=west] at ($(T)+(0.12,0)$) {Tx $\vct t$ (shared)};
 \node[estvs=cblue!60] at (a2) {}; \node[estvs=cblue!60] at (a3) {};
 \node[estvs=corange!60] at (b2) {}; \node[estvs=corange!60] at (b3) {};
 \node[cblue,anchor=south] at ($(a2)+(0,0.1)$) {$\vct s_{12}$};
 \node[cblue,anchor=north] at ($(a3)+(0,-0.1)$) {$\vct s_{13}$};
 \node[corange,anchor=south] at ($(b2)+(0,0.1)$) {$\vct s_{22}$};
 \node[corange,anchor=south] at ($(b3)+(0,0.1)$) {$\vct s_{23}$};
 \node[estvs=gray!40] at (-0.95,3.75) {}; \node[anchor=west] at (-0.8,3.75) {estimated VS};
\end{tikzpicture}
\caption{Two overlapping patches with centers $\vct c_j$ and radii $R_j$, each with its own estimated VSs $\vct s_{jk}$ and the shared Tx. At voxel $i$, the local predictions $\widehat{\vct y}_i^{(j)}$ are combined by the weights $\varpi_j(\vct x_i)$ in \eqref{eq:vsa}.}
\label{fig:vsa}
\end{figure}

To combine the local predictions smoothly, we assign each patch a weight that vanishes at its boundary and is zero outside it. Let $\varsigma$ denote the distance to a patch center normalized by its radius. We use the Wendland function $\psi(\varsigma)=(1-\varsigma)_+^4(4\varsigma+1)$, where $(\cdot)_+=\max\{\cdot,0\}$. This function has continuous first and second derivatives. The normalized patch weights are given by
\begin{equation}
 \varpi_j(\vct x)=\frac{\psi(\|\vct x-\vct c_j\|/R_j)}{\sum_{l=1}^J\psi(\|\vct x-\vct c_l\|/R_l)},
 \label{eq:pou}
\end{equation}
which are nonnegative and sum to one and thus form a partition of unity~\cite{wendland1995compact,babuska1997pou}. Thus, \eqref{eq:vsa} takes a weighted average of the local predictions of the same label in the overlap of patches, rather than adding their powers, as illustrated in Fig.~\ref{fig:vsa}.

\textit{VSs and unit responses:}
The source location determines the AoA and distance-dependent path loss of each component. Let $\vct u_{jk}(\vct x)=(\vct s_{jk}-\vct x)/\|\vct s_{jk}-\vct x\|$ denote the AoA of component $(j,k)$ at $\vct x$. We take the patch center as the reference position and define the relative path-loss factor as $\eta_{jk}(\vct x)=\|\vct s_{jk}-\vct c_j\|^2/\|\vct s_{jk}-\vct x\|^2$. Let $\alpha_{jk}(\vct x)$ denote the directional coefficient, defined as the component power at $\vct x$ normalized to the reference distance. The component power at $\vct x$ is then modeled as $\alpha_{jk}(\vct x)\eta_{jk}(\vct x)$.

Next, we account for the array beam patterns. Let $\vct f(\vct u)\in[0,1]^{Q+1}$ denote the beam-pattern vector produced by a plane wave with direction $\vct u$ and unit power. The beam powers are given by $[\vct f(\vct u)]_q=|\vct a(\vct v_q)^\HH\vct a(\vct u)|^2/N^2$ for $q\le Q$, and $[\vct f(\vct u)]_{Q+1}=1$ corresponds to the channel gain.

Within each voxel, we approximate the directional coefficient by its center value $\alpha_{jk}(\vct x_i)$. We obtain the unit response by setting this coefficient to one and averaging the beam powers and the gain over the sample points as in \eqref{eq:aps} and \eqref{eq:gain}. The unit response is given by
\begin{equation}
 \vct\phi_{ijk}=\frac1M\sum_{m=1}^M\eta_{jk}(\vct x_{im})\,\vct f\big(\vct u_{jk}(\vct x_{im})\big)\in\Real_+^{Q+1}.
 \label{eq:signature}
\end{equation}
Equation~\eqref{eq:signature} captures the variation in AoA and distance-dependent path loss across the voxel and accounts for the array beam patterns at each sample point. 

\textit{Directional coefficients:}
Let $\calT_j$ denote the set of fitting voxels in patch $j$. We index these voxels by $r$. For component $(j,k)$, let $\alpha_{jkr}$ denote its nonnegative directional coefficient at fitting voxel $r$. These \emph{voxel coefficients} are estimated jointly with the VS locations and stored in the VSA. At an unacquired location $\vct x$, we predict $\alpha_{jk}(\vct x)$ from the voxel coefficients of the same component using ray-guided coefficient extension. Specifically, we average these coefficients with weights based on the separations between $\vct x$ and the fitting voxels along and across the rays from $\vct s_{jk}$.

\subsection{Problem Formulation}
Our objective is to construct a compact VSA for predicting the APS and gain at the unacquired voxels. The available information includes the acquired labels, all voxel centers and sample coordinates, the Tx location, and the known array and beams. The scene geometry, material properties, path identities, and LoS labels are unavailable.

Let $\zeta=(K,J)$ denote a VSA structure in the candidate set $\mathcal Z$, with $K$ components per patch and $J$ patches. Let $\vct\theta$ collect the VS locations, voxel coefficients, and extension widths. The patch centers and radii are fixed for each candidate structure.

Let $F_{\zeta,\vct\theta}$ denote the prediction function in \eqref{eq:vsa}. For each structure $\zeta$, let $\mathcal C_\zeta(\calT)$ denote the set of candidate parameter estimates obtained by fitting the VSA on $\calT$. Let $S$ denote the validation score used to compare the predicted and measured labels on $\calV$. We seek the VSA structure and parameter vector that minimize this score, as follows:
\begin{equation}
 \text{(P1)}\quad (\widehat\zeta,\widehat{\vct\theta})=\arg\min_{\zeta\in\mathcal Z,\ \vct\theta\in\mathcal C_\zeta(\calT)}\ S\big(\{F_{\zeta,\vct\theta}(\vct x_i),\vct y_i\}_{i\in\calV}\big).
 \label{eq:p1}
\end{equation}
Problem (P1) selects the structure and fitted parameters with the lowest validation score. The selected VSA is kept fixed and used to predict the labels on $\calU$.

\section{Ray-Guided Directional Coefficient Model}\label{sec:extension}
In this section, we model the directional coefficients at unacquired locations using the voxel coefficients and VS geometry.

\begin{figure}[t]\centering
\begin{tikzpicture}[x=1cm,y=1cm,vsafig]
 \clip (-2.6,-1.75) rectangle (5.95,2.65);
 \coordinate (S) at (-2,0.3); \coordinate (T) at (2,0.3);
 \coordinate (F1) at (0,-0.6); \coordinate (F2) at (0,1.4);
 \fill[corange!10] (F1)--($(S)!3.9!(F1)$)--($(S)!3.9!(F2)$)--(F2)--cycle;
 \fill[gray!15] (-2.75,-1.75) rectangle (0,2.65);
 \draw[dashed,gray!60!black,line width=0.4pt] (0,-1.75)--(0,2.65);
 \draw[line width=1.6pt] (F1)--(F2);
 \node[anchor=west] at (0.05,-0.75) {facet};
 \node[gray!50!black] (mp) at (-1.2,-1.2) {mirror plane}; \draw[gray!55,line width=0.3pt] (mp.east)--(0,-1.1);
 \draw[cons,corange!80!black] (S)--(F1) (S)--(F2);
 \draw[corange!80!black,line width=0.35pt] (F1)--($(S)!3.9!(F1)$) (F2)--($(S)!3.9!(F2)$);
 \draw[dotted,gray!60!black,line width=0.4pt] (S)--(T);
 \coordinate (Xr) at (2.2,1.0875);
 \coordinate (X) at ($(Xr)+(10.6:0.75)+(100.6:0.28)$);
 \path[name path=sx] (S)--(X); 
 \draw[cons,gray!60!black] (S)--(0,0.675);
 \draw[gray!60!black,line width=0.35pt] (0,0.675)--(5.6,1.725);
 \draw[gray!60!black,line width=0.35pt,densely dotted] ($(S)!0.409!(X)$)--($(S)!1.555!(X)$);
 \begin{scope}[shift={(Xr)},rotate=10.6]
  \fill[cblue!10] (0,0) ellipse (1.3 and 0.38);
  \draw[cblue,line width=0.5pt] (0,0) ellipse (1.3 and 0.38);
  \draw[<->,cblue,line width=0.35pt] (-1.3,-0.54)--(1.3,-0.54) node[right] {$2\sigma^{\parallel}_{jk}$};
 \end{scope}
 \draw[<->,cblue,line width=0.35pt] ($(Xr)+(10.6:-1.48)+(100.6:-0.38)$)--++(100.6:0.76) node[midway,left] {$2\sigma^{\perp}_{jk}$};
 \draw[->,cblue,main,shorten >=3pt,shorten <=3pt] (Xr)--(X);
 \draw[anch] ($(Xr)+(-0.09,-0.09)$) rectangle ++(0.18,0.18);
 \draw[query] ($(X)+(-0.1,-0.1)$) rectangle ++(0.2,0.2);
 \node[anchor=north] (al) at (3.5,0.62) {fitting voxel $\vct x_r$}; \draw[line width=0.3pt,gray!60!black] (al.north)--($(Xr)+(0.05,-0.1)$);
 \node[anchor=south] at ($(X)+(0.1,0.15)$) {unacquired $\vct x$};
 \node[tx] at (T) {}; \node[anchor=north] at ($(T)+(0,-0.12)$) {Tx $\vct t$};
 \node[imsrc] at (S) {}; \node[anchor=north,align=center] at ($(S)+(0.1,-0.12)$) {image\\source $\vct s_\ell$};
 \node[corange!80!black,anchor=east] at (5.7,-1.2) {lit by the finite facet};
 \node[gray!45!black] at (-1.35,1.95) {gate $\approx0$};
\end{tikzpicture}
\caption{Ray-guided coefficient extension for a single reflection, with the VS at the image source. The voxel coefficient at $\vct x_r$ is extended to $\vct x$ by a weight that decays slowly along the ray and rapidly across it, while the gray half-space behind the mirror plane is suppressed by the gate.}
\label{fig:physics}
\end{figure}
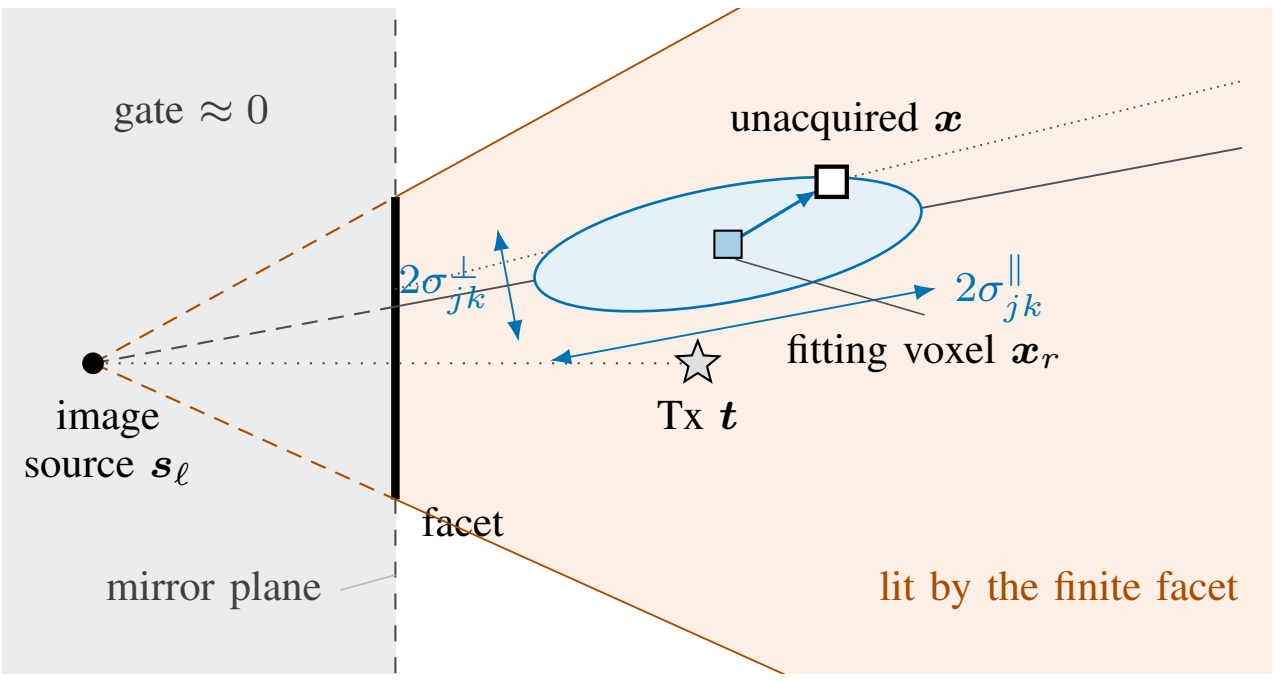

\subsection{Extension Weights and Mirror Gate}
As illustrated in Fig.~\ref{fig:physics}, sparse fitting voxels rarely lie exactly on the target ray. Thus, the extension weights account for the separations between $\vct x$ and the fitting voxels along and across the ray. Specifically, let $\bar{\vct x}=(\vct x+\vct x_r)/2$ denote their midpoint and $\vct d_{jkr}(\vct x)=(\bar{\vct x}-\vct s_{jk})/\|\bar{\vct x}-\vct s_{jk}\|$ the ray direction at the midpoint. The longitudinal and transverse separations are given by
\begin{equation}
 \Delta_\parallel=\vct d_{jkr}(\vct x)^\T(\vct x-\vct x_r),\qquad \Delta_\perp^2=\|\vct x-\vct x_r\|^2-\Delta_\parallel^2,
 \label{eq:rayframe}
\end{equation}
where $|\Delta_\parallel|$ and $\Delta_\perp$ are unchanged when $\vct x$ and $\vct x_r$ are interchanged.

In the proposed model, the directional coefficient at $\vct x$ is given by
\begin{align}
 \alpha_{jk}(\vct x)&=g_{jk}(\vct x)\sum_{r\in\calT_j}\omega_{jkr}(\vct x)\,\alpha_{jkr},\label{eq:transport}\\
 \omega_{jkr}(\vct x)&\propto\exp\Big(-\frac{\Delta_\perp^2}{2(\sigma^{\perp}_{jk})^2}-\frac{\Delta_\parallel^2}{2(\sigma^{\parallel}_{jk})^2}\Big),\label{eq:transport-weights}
\end{align}
where the weights $\omega_{jkr}(\vct x)$ are normalized to sum to one over $\calT_j$, $\sigma^{\perp}_{jk}$ and $\sigma^{\parallel}_{jk}$ are the transverse and longitudinal widths that control the averaging ranges across and along the ray, respectively, and $g_{jk}(\vct x)\in[0,1]$ is the mirror gate. Thus, $0\le\alpha_{jk}(\vct x)\le\max_{r\in\calT_j}\alpha_{jkr}$. With $\sigma^{\parallel}_{jk}>\sigma^{\perp}_{jk}$, the average extends farther along the ray than across it, while a finite $\sigma^{\parallel}_{jk}$ keeps it local. Each estimated VS has its own pair of widths, and the Tx has one pair shared by all patches.

The mirror gate suppresses the coefficient behind the last mirror plane. For a single reflection, the last mirror plane is the Tx--VS perpendicular bisector. For higher-order paths, we use the same bisector as an approximation of the last mirror plane.

Let $\vct m_{jk}=(\vct t+\vct s_{jk})/2$ and $\vct n_{jk}=(\vct t-\vct s_{jk})/\|\vct t-\vct s_{jk}\|$ denote the midpoint of the Tx and the VS and the unit normal of their perpendicular bisector towards the Tx, respectively. Let $\delta_{\rm g}>0$ be a transition width proportional to the voxel size. For $k\ge2$, the gate is given by
\begin{equation}
 g_{jk}(\vct x)=\Big(1+\exp\Big(-\frac{(\vct x-\vct m_{jk})^\T\vct n_{jk}}{\delta_{\rm g}}\Big)\Big)^{-1},
 \label{eq:gate}
\end{equation}
which is close to one on the Tx side of the bisector and close to zero on the VS side. For the Tx, we set $g_{j1}=1$.

\subsection{Parameter Count and Storage}\label{sec:params}
The fitted parameters are the estimated VS locations, their extension widths, the shared pair of Tx widths, and the voxel coefficients. With at most $J$ patches and $K$ components per patch, the number of fitted scalar parameters is bounded by
\begin{equation}
 N_\theta\le3J(K-1)+2\big(J(K-1)+1\big)+K\textstyle\sum_{j=1}^J|\calT_j|,
 \label{eq:params}
\end{equation}
where the three terms count the VS coordinates, the widths, and the voxel coefficients, respectively. The equality holds when all $J$ patches and $K$ components are retained. It is observed from \eqref{eq:params} that $N_\theta$ grows linearly with $K$ and with the total number of fitting voxels. Moreover, $N_\theta$ does not depend on the number of beams $Q$, while storing the measured APS requires $Q$ beam powers per acquired voxel.

\section{VS Depth Identifiability and Coefficient Extension Error}\label{sec:analysis}
In this section, we analyze the identifiability of the VS depth and derive a bound on the coefficient extension error to guide the VSA estimation algorithm. The results motivate source proposals based on angular parallax, inverse-distance parameterization of VS locations, and separate longitudinal and transverse extension widths.

\subsection{Identifiability of the VS Depth}\label{sec:depth}
We refer to the distance from a receiver to a VS as its \emph{depth}. The VS depth is mainly determined by angular parallax, which is the change in its AoA across receiver locations. This is because the APS mainly reveals source directions, and the voxel coefficients absorb the power levels at the fitting voxels.

Suppose that all sample points lie on one ray from a VS $\vct s$, i.e., $\vct x_{im}=\vct s+\tau_{im}\vct d_0$ with $\tau_{im}>0$, where $\vct d_0$ is a fixed unit direction. Then, moving the VS to $\vct s'=\vct s-\mu\vct d_0$ for any $\mu\ge0$ keeps the AoA $-\vct d_0$ at every sample point. Thus, the AoAs observed along one ray cannot determine the depth. Observations from different rays are therefore needed to estimate it.

To quantify the sensitivity of depth estimation to AoA errors, consider a VS $\vct s$ observed from two locations $\vct x_1$ and $\vct x_2$ at distances $\rho_1$ and $\rho_2$, respectively. Let $\vartheta$ denote the angle between the two rays from $\vct s$. We define the \emph{transverse baseline} as the distance from $\vct x_2$ to the line through $\vct s$ and $\vct x_1$, given by $B_\perp=\rho_2\sin\vartheta$.
\begin{proposition}\label{prop:parallax}
Suppose that $\rho_1$ is estimated by intersecting the two rays. If the AoA at $\vct x_2$ is perturbed by a small angle $\delta$ in the plane of the two rays, the resulting depth error is given by
\begin{equation}
 \delta\rho_1=\frac{\rho_2}{\sin\vartheta}\,\delta+O(\delta^2)=\frac{\rho_2^2}{B_\perp}\,\delta+O(\delta^2).
 \label{eq:parallax}
\end{equation}
Moreover, if the AoA errors at both locations are independent with standard deviation $\sigma_a$, the standard deviation of the estimated depth is $\sigma_a(\rho_2^2/\sin^2\vartheta+\rho_1^2\cot^2\vartheta)^{1/2}$ to the first order.
\end{proposition}
\begin{proof}
See Appendix~\ref{app:parallax}.
\end{proof}
Proposition~\ref{prop:parallax} shows that the depth error grows with the square of the depth and decreases with the transverse baseline. For $\rho_1\approx\rho_2\approx\rho$ and small $\vartheta$, the standard deviation reduces to $\sqrt2\rho^2\sigma_a/B_\perp$. In contrast, for $\rho_1\approx\rho_2$, the inverse depth changes by $\delta(1/\rho_1)\approx-\delta/B_\perp$. This expression does not depend on $\rho$ and motivates the inverse-distance parameterization of VS locations.

Proposition~\ref{prop:parallax} also reveals a trade-off in the patch size. A larger patch provides a longer transverse baseline and thus a more accurate depth, while a smaller patch keeps its set of visible VSs small. Based on these results, the algorithm generates candidate VSs by intersecting the rays from different fitting voxels. Moreover, it selects the number of patches $J$ on $\calV$, since $J$ controls the patch size.

\subsection{Coefficient Extension Error}\label{sec:transporterror}
Next, we analyze the error of predicting the directional coefficient at an unacquired location $\vct x$ from the voxel coefficients. To isolate this error, we assume that the VS is located at the image source $\vct s$ of a reflected path, omit the indices $(j,k)$, and consider the weighted average in \eqref{eq:transport} before the mirror gate.

We first describe the ideal coefficient. Let $\mathcal H$ denote the receiver side of the last mirror plane, with $\mathcal H=\Real^3$ for LoS, and let $\kappa(\vct x)\in\{0,1\}$ indicate whether the last segment to $\vct x$ is unblocked. Let $\vct e(\vct x)=(\vct x-\vct s)/\|\vct x-\vct s\|$ denote the ray direction from $\vct s$ to $\vct x$, and let $\tilde\gamma(\vct e)\ge0$ denote the directional power factor at the reference distance. By ray invariance, the ideal coefficient at $\vct x$ is given by
\begin{equation}
 \alpha^\star(\vct x)=\tilde\gamma(\vct e(\vct x))\,\mathbf1\{\vct x\in\mathcal H\}\,\kappa(\vct x).
 \label{eq:ideal-coefficient}
\end{equation}
The factor $\tilde\gamma$ can change abruptly across the directions through facet edges, which form a finite set of curves on $\Sphere$. Between these edge curves, we assume that $|\tilde\gamma(\vct e)-\tilde\gamma(\vct e')|\le L\angle(\vct e,\vct e')$, where $\angle(\vct e,\vct e')$ denotes the angle between $\vct e$ and $\vct e'$.

We then divide the fitting voxels into two groups. Let $\vartheta_r=\angle(\vct e(\vct x),\vct e(\vct x_r))$ denote the angle between the rays from $\vct s$ to $\vct x$ and to $\vct x_r$. Let $\mathcal B$ denote the set of boundary voxels, defined as the fitting voxels whose rays are separated from that of $\vct x$ by an edge curve or whose blockage states differ from that of $\vct x$. Let $\bar\alpha=\max_{\vct x}\alpha^\star(\vct x)$.

\begin{proposition}\label{prop:transport}
Suppose that $\vct x$ and the fitting voxels $\vct x_r$, $r\in\calT_j$, lie in $\mathcal H$, and that the voxel coefficients are $\alpha_r=\alpha^\star(\vct x_r)+n_r$, where the errors $n_r$ are independent with zero mean and variance at most $\sigma_n^2$. For nonnegative weights $\omega_r$ that sum to one and do not depend on $\{n_r\}$, the weighted average $\alpha(\vct x)=\sum_r\omega_r\alpha_r$ satisfies
\begin{equation}
 \mathbb E|\alpha(\vct x)-\alpha^\star(\vct x)|\le\underbrace{L\sum_{r\notin\mathcal B}\omega_r\vartheta_r}_{\rm angular}+\underbrace{\bar\alpha\sum_{r\in\mathcal B}\omega_r}_{\rm boundary}+\underbrace{\sigma_n\Big(\sum_r\omega_r^2\Big)^{1/2}}_{\rm noise},
 \label{eq:transporterror}
\end{equation}
where the expectation is taken over $\{n_r\}$. Moreover, $\vartheta_r$ and the transverse separation $\Delta_{\perp,r}$ in \eqref{eq:rayframe} satisfy
\begin{equation}
 \sin\vartheta_r=\frac{\|\bar{\vct x}_r-\vct s\|}{\|\vct x-\vct s\|\,\|\vct x_r-\vct s\|}\,\Delta_{\perp,r},
 \label{eq:angle}
\end{equation}
where $\bar{\vct x}_r=(\vct x+\vct x_r)/2$.
\end{proposition}
\begin{proof}
See Appendix~\ref{app:transport}.
\end{proof}

The angular term in \eqref{eq:transporterror} is caused by the variation of $\tilde\gamma$ across the rays of non-boundary voxels. For nearby fitting voxels, \eqref{eq:angle} gives $\vartheta_r\approx\Delta_{\perp,r}/\|\vct x-\vct s\|$. Thus, this term depends mainly on the transverse separations. The angular contribution vanishes for fitting voxels on the same ray as $\vct x$ regardless of their longitudinal separations.

The boundary term is proportional to the total weight on boundary voxels. It can remain large near these boundaries. The noise term is caused by voxel coefficient errors and decreases as $\sum_r\omega_r^2$ decreases. Thus, averaging more fitting voxels along a ray can reduce the noise term without increasing the angular term. A small transverse width limits angular mixing. These results motivate separate longitudinal and transverse widths in \eqref{eq:transport}.

We learn the widths by leave-one-out reconstruction of the measured APS and gain, where each fitting voxel is predicted from the other fitting voxels and compared with its measured label.

\section{VSA Fitting and Model Selection Algorithm}\label{sec:algorithm}
In this section, we solve (P1) by fitting the VSA on $\calT$ and selecting its structure and parameters on $\calV$. For fixed VS locations and extension widths, the prediction in \eqref{eq:vsa} is linear in the voxel coefficients. However, fitting the VS locations is nonconvex. Therefore, we first fix the patches, then propose the VS locations by greedy selection, where the voxel coefficients are obtained by convex optimization, and finally refine all parameters jointly. Table~\ref{alg:vsa} summarizes the proposed algorithm.

To reduce the fitting cost, we uniformly subsample both angular axes to obtain a fixed subset $\mathcal Q_{\rm fit}$ of $Q_{\rm fit}$ beams. Validation and prediction use all $Q$ beams.

\subsection{Patch Construction}
We choose the patch centers from the fitting voxels by farthest-point sampling, where each new center is the fitting voxel farthest from the existing centers, given by
\begin{equation}
 \vct c_j=\arg\max_{\vct x_r,\,r\in\calT}\ \min_{l<j}\|\vct x_r-\vct c_l\|,\quad j=2,\ldots,J,
 \label{eq:fps}
\end{equation}
with a randomly chosen fitting voxel as $\vct c_1$. This spreads the patches evenly over the acquired region. We then set each radius $R_j$ slightly larger than needed for the patch to contain at least $T_{\min}$ fitting voxels and for every voxel center to lie inside the patches of its two nearest centers. The centers and radii are then fixed.

\subsection{Convex Fitting of Voxel Coefficients}
For fixed VS locations, we fit the coefficients of each fitting voxel independently, ignoring coefficient extension and the other patches. For fitting voxel $r$ in patch $j$, let $\vct y_r$ contain its $Q_{\rm fit}$ beam powers and gain, and let the columns of $\vct\Phi_r$ be the corresponding unit responses of the components. The coefficient vector $\vct\alpha_r=[\alpha_{j1r},\ldots,\alpha_{jKr}]^\T$ is given by
\begin{equation}
 \vct\alpha_r=\arg\min_{\vct\alpha\ge\vct0}\ \big\|\vct W_r(\vct\Phi_r\vct\alpha-\vct y_r)\big\|^2+\lambda_{\rm reg}\|\vct C_r\vct\alpha\|^2,
 \label{eq:nnls}
\end{equation}
where $\vct W_r=\operatorname{diag}(\|\vct p_r\|^{-1}\vct I,\,G_r^{-1})$ balances the APS and gain errors, the diagonal matrix $\vct C_r$ contains the column norms of $\vct W_r\vct\Phi_r$, and the small weight $\lambda_{\rm reg}>0$ stabilizes the solution for similar unit responses. We solve this nonnegative least-squares (NNLS) problem using a standard algorithm~\cite{lawson1995nnls}. At zero-gain fitting voxels, we initialize the coefficients to a small positive value to allow logarithmic parameterization.

\subsection{VS Proposal and Greedy Selection}
We form candidate VS locations in three ways. First, we fit a single-patch point-source model to all fitting labels and share its source locations across the patches. Second, we extract the APS peak directions of the fitting voxels near the patch center by matching pursuit and place candidates along each direction at several distances. Third, to exploit angular parallax, we intersect the rays from two fitting voxels $\vct x_r$ and $\vct x_{r'}$ with peak directions $\vct u$ and $\vct u'$. The candidate is the midpoint of the closest points on the two rays, given by
\begin{align}
 \vct s&=\tfrac12\big(\vct x_r+\tau\vct u+\vct x_{r'}+\tau'\vct u'\big),\nonumber\\
 (\tau,\tau')&=\arg\min_{\tau,\tau'}\big\|\vct x_r+\tau\vct u-\vct x_{r'}-\tau'\vct u'\big\|.
 \label{eq:ray-meeting}
\end{align}
Two rays from the same source nearly intersect at it, so \eqref{eq:ray-meeting} estimates the depth from the parallax. Ray pairs with a large gap are unlikely to share a source and are discarded.

Starting from the Tx, we greedily add up to $K-1$ VSs to each patch. Let $\vct z_r=\vct W_r(\vct y_r-\vct\Phi_r\vct\alpha_r)$ denote the weighted residual of fitting voxel $r$, and let $\tilde{\vct\phi}_r(\vct s)$ denote the weighted unit response $\vct W_r\vct\phi_r(\vct s)$ of a candidate at $\vct s$. We score each candidate by
\begin{equation}
 \Gamma_j(\vct s)=\sum_{r\in\calT_j}e^{-\|\vct x_r-\vct c_j\|^2/(2R_j^2)}\,\frac{\big(\tilde{\vct\phi}_r(\vct s)^\T\vct z_r\big)_+^2}{\|\tilde{\vct\phi}_r(\vct s)\|^2},
 \label{eq:greedy-score}
\end{equation}
which sums the residual reductions by nonnegative projection, with greater weight on fitting voxels near the patch center. We add the candidate with the largest score and refit \eqref{eq:nnls}, and stop early if the score becomes negligible.

\subsection{Joint Fitting with Leave-One-Out Reconstruction}\label{sec:loo}
We jointly refine the VS locations, voxel coefficients, and extension widths using mini-batches from $\calT$. Each VS location is parameterized by its direction $\vct b_{jk}$ and inverse distance $\varrho_{jk}$ from the patch center, so that $\vct s_{jk}=\vct c_j+\vct b_{jk}/\varrho_{jk}$. Following Proposition~\ref{prop:parallax}, the inverse distance is less sensitive to AoA errors than the distance itself. The direction and inverse distance may deviate from their proposals only within bounded ranges, which keeps each VS near its proposal when the parallax is weak. The coefficients and widths are parameterized by their logarithms to ensure positivity. We initialize the widths in proportion to the median spacing between neighboring fitting voxels, using a larger factor for the longitudinal width.

The cosine similarity in linear scale is dominated by the strongest beams. To also fit the weaker paths, we compare APSs on a dB scale. Specifically, we arrange the beam powers by elevation and azimuth and normalize them as images. For $G_i>0$, let $P_i^{\rm ref}=\max_q[\vct p_i]_q$ denote the measured peak power over the beams in use. Given the dB range $[d_{\min},d_{\max}]$, the image of an APS $\vct p$ is given by
\begin{equation}
 [\mathcal I_i(\vct p)]_q=\frac{\operatorname{clip}\big(10\log_{10}([\vct p]_q/P_i^{\rm ref})\big)-d_{\min}}{d_{\max}-d_{\min}},
 \label{eq:aps-image}
\end{equation}
where $\operatorname{clip}(\cdot)$ limits its argument to $[d_{\min},d_{\max}]$ and maps zero power to $d_{\min}$. The measured and predicted APSs share $P_i^{\rm ref}$, so their image difference retains absolute beam-power errors.

For mini-batch $b$, let $\calT_b^+$ and $\calT_b^0$ denote the positive-gain and zero-gain voxels, respectively. For $i\in\calT_b^+$, define the gain error as $\Delta G_i=10\log_{10}(\widehat G_i/G_i)$. Let $h(\cdot)$ denote the smooth-$\ell_1$ function, with quadratic and linear penalties near zero and for large errors, respectively. We combine the APS and gain errors in the reconstruction loss
\begin{align}
 \mathcal L^{(b)}={}&\frac1{|\calT_b^+|}\sum_{i\in\calT_b^+}\Big[1-\frac{\widehat{\vct p}_i^\T\vct p_i}{\|\widehat{\vct p}_i\|\,\|\vct p_i\|}\nonumber\\
 &+\frac{\lambda_{\rm I}}{Q_{\rm fit}}\big\|\mathcal I_i(\widehat{\vct p}_i)-\mathcal I_i(\vct p_i)\big\|^2+\lambda_G\,h(\Delta G_i)\Big]\nonumber\\
 &+\frac{\lambda_0}{|\calT_b^0|}\sum_{i\in\calT_b^0}\log^2\Big(1+\frac{\widehat G_i}{s_b}\Big),
 \label{eq:reconstruction-loss}
\end{align}
where the APSs use $\mathcal Q_{\rm fit}$ and $\lambda_{\rm I},\lambda_G,\lambda_0>0$ are fixed weights. The scale $s_b$ is the median positive gain in the batch, or in $\calT$ if the batch has none. Terms over empty sets are omitted. The three bracketed terms measure the APS shape, dB image, and gain errors, respectively; the last term penalizes predicted power at zero-gain voxels.

Direct reconstruction at a fitting voxel can rely on its own coefficients and thus provides little information about coefficient extension. To learn extension from other fitting voxels, we also reconstruct fitting voxel $r$ after excluding its coefficients from every contributing patch. In patch $j$, the resulting coefficient is given by
\begin{equation}
 \alpha_{jk}^{(-r)}(\vct x_r)=g_{jk}(\vct x_r)\frac{\sum_{r'\in\calT_j\setminus\{r\}}\omega_{jkr'}(\vct x_r)\alpha_{jkr'}}{\sum_{r'\in\calT_j\setminus\{r\}}\omega_{jkr'}(\vct x_r)}.
 \label{eq:loo-coefficient}
\end{equation}
The denominator renormalizes the weights over the remaining fitting voxels. Let $\mathcal L_{\rm dir}^{(b)}$ and $\mathcal L_{\rm loo}^{(b)}$ denote \eqref{eq:reconstruction-loss} with direct and leave-one-out predictions, respectively. We solve
\begin{equation}
 \min_{\vct\theta}\ \ \mathbb E_b\Big[\tfrac12\mathcal L_{\rm dir}^{(b)}+\tfrac12\mathcal L_{\rm loo}^{(b)}\Big]+\mathcal R(\vct\theta),
 \label{eq:joint-fitting}
\end{equation}
where $\mathbb E_b$ averages over mini-batches. The regularizer $\mathcal R(\vct\theta)$ penalizes the VS location offsets and the deviations of the log-coefficients and log-widths from their initial values. The widths are held fixed in $\mathcal L_{\rm dir}^{(b)}$, so their reconstruction gradients come only from $\mathcal L_{\rm loo}^{(b)}$. Thus, the widths are learned by predicting withheld fitting voxels from the others. We solve \eqref{eq:joint-fitting} using Adam~\cite{kingma2015adam}.

\subsection{Validation and Model Selection}\label{sec:selection}
During refinement, the parameter estimates at regular validation steps form the candidate set $\mathcal C_\zeta(\calT)$ in (P1). We evaluate each estimate on $\calV$ using all $Q$ beams and retain the checkpoint with the lowest score. The APS images are compared using the structural similarity index (SSIM)~\cite{wang2004ssim}. For a zero-gain validation voxel, we use the median $P_i^{\rm ref}$ over positive-gain validation voxels as the reference in \eqref{eq:aps-image}. Let $\overline{\rm SSIM}_+$ and $\overline{\rm SSIM}_0$ denote the mean image SSIM over positive-gain and zero-gain validation voxels, respectively. Let $\overline{|\Delta G|}_+$ denote the mean absolute gain error in dB over positive-gain validation voxels. With weights $c_G,c_0>0$, the validation score is given by
\begin{equation}
 S=1-\overline{\rm SSIM}_++c_G\,\overline{|\Delta G|}_+ +c_0\,(1-\overline{\rm SSIM}_0),
 \label{eq:score}
\end{equation}
where the last term is omitted if $\calV$ contains no zero-gain voxel.

We select the structure and fitted parameters with the lowest score across all candidate $(K,J)$ and checkpoints, as required by (P1). The selected VSA predicts the labels on $\calU$ without refitting on $\calV$.

\begin{table}[t]\centering\caption{Proposed Algorithm for Constructing the VSA}\label{alg:vsa}
\small\setlength{\tabcolsep}{5.5pt}\begin{tabular}{p{0.05\columnwidth}p{0.86\columnwidth}}\toprule
\multicolumn{2}{p{0.93\columnwidth}}{\textbf{Input:} labels $\{\vct y_i\}_{i\in\calT\cup\calV}$, sample points, $\vct t$, array, beams, candidate set of $(K,J)$.}\\
\multicolumn{2}{p{0.93\columnwidth}}{\textbf{Output:} VSA predictions $\widehat{\vct y}_i$, $i\in\calU$.}\\\midrule
1&Fit a preliminary single-patch point-source model on $\calT$ to obtain a shared pool of candidate locations.\\
2&\textbf{for} each $(K,J)$ \textbf{do}\\
3&\quad Build up to $J$ patches by farthest-point sampling and compute \eqref{eq:pou}.\\
4&\quad Add candidates along the APS peak directions of the fitting voxels and at the midpoints of nearly intersecting rays from different fitting voxels; starting from the Tx, add up to $K-1$ VSs greedily, refitting the voxel coefficients by \eqref{eq:nnls} after each addition.\\
5&\quad Initialize the widths from the fitting-voxel spacing; refine the locations, coefficients, and widths with the direct and leave-one-out losses; score the checkpoints on $\calV$ by \eqref{eq:score}.\\
6&\textbf{end for}\\
7&Select $(K,J)$ and the checkpoint with the lowest score; freeze the VSA, and predict $\widehat{\vct y}_i$, $i\in\calU$, by \eqref{eq:vsa}.\\
\bottomrule
\end{tabular}\end{table}

\subsection{Computational Complexity}
For each patch covering a voxel, coefficient extension costs $O(K|\calT_j|)$ operations, and direct unit-response evaluation costs $O(KMNQ)$. To reduce the latter cost, we expand the beam pattern as
\begin{equation}
 [\vct f(\vct u)]_q=\frac1{N^2}\sum_{n=1}^N\sum_{n'=1}^N e^{\jmath2\pi(\vct r_n-\vct r_{n'})^\T(\vct u-\vct v_q)/\lambda},
 \label{eq:beam-differences}
\end{equation}
for $q=1,\ldots,Q$. Element pairs with the same position difference share a phase factor. Let $N_{\rm d}$ denote the number of distinct differences~\cite{hoctor1990coarray,pal2010nested}. Accumulating their contributions over components and sample points costs $O(KMN_{\rm d})$ per patch. A fixed matrix then maps the accumulated factors to all beams at a cost of $O(N_{\rm d}Q)$. The total cost per predicted voxel is
\begin{equation}
 O\Big(\sum_{j:\varpi_j(\vct x_i)>0}K\big(|\calT_j|+MN_{\rm d}\big)+N_{\rm d}Q\Big).
 \label{eq:prediction-cost}
\end{equation}

For fitting, let $B_{\rm fit}$ denote the batch size and $T_{\rm fit}=|\calT|$. We compute the Gaussian weights between each batch voxel and all fitting voxels for every patch, excluding voxels outside $\calT_j$ before normalization. Treating the array size as constant, the cost per refinement update is
\begin{equation}
 O\big(JKB_{\rm fit}T_{\rm fit}+JKMB_{\rm fit}Q_{\rm fit}\big),
 \label{eq:fitting-cost}
\end{equation}
where the two terms account for coefficient extension and unit-response evaluation, respectively. In comparison, interpolation stores $O(T_{\rm fit}Q)$ coefficients and requires $O(T_{\rm fit}Q)$ operations per predicted voxel. Kriging additionally stores an $O(T_{\rm fit}^2)$ matrix for solving its fitting equations.

\section{Simulation Results}\label{sec:simulation}
In this section, we evaluate the proposed VSA using ray-tracing (RT)-based simulations in an indoor scene and an outdoor scene. The VSA is compared with spatial interpolation and a Gaussian-splatting radiance field, all using the same acquired labels. We first examine the APS prediction accuracy under different acquisition ratios and Tx positions. We then evaluate the beam selection performance and the measurement savings. Furthermore, we examine whether the estimated VSs agree with the image sources in the scene, and evaluate the trade-off between accuracy and model size. Finally, we study the effect of the propagation mechanisms on the prediction accuracy.

\subsection{Simulation Setup}
\begin{figure*}[t]\centering
\includegraphics[width=\textwidth]{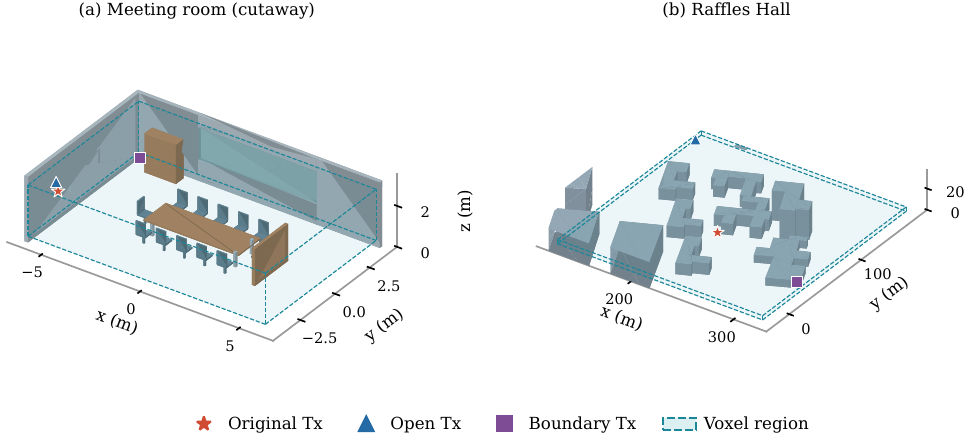}
\caption{Simulation scenes, Tx positions, and voxel regions. (a) Indoor meeting room, with the ceiling and front walls omitted for visualization. (b) Outdoor area around Raffles Hall.}
\label{fig:scenes}
\end{figure*}

We consider the two scenes in Fig.~\ref{fig:scenes}. The first is a synthetic indoor meeting room with concrete walls, a glass window, a table, a cabinet, and a portable screen. The second is an outdoor area around Raffles Hall at the National University of Singapore, whose building footprints are taken from OpenStreetMap with assumed heights and materials. The channels are computed by Sionna RT~\cite{hoydis2023sionna} with up to three interactions per path, of which at most one is a wedge diffraction. The labels are then obtained by \eqref{eq:aps} and \eqref{eq:gain}. In each scene, we consider three Tx positions to vary the LoS coverage, referred to as \emph{original}, \emph{open}, and \emph{boundary}. The original position is the reference position. The open position has LoS to most voxels, while the boundary position is next to an obstacle and has no LoS to most voxels.

The main data set, denoted by D3D, includes both specular reflections and diffraction. To examine the effect of the propagation mechanisms, we also generate two data sets for the original Tx. D1 includes the LoS path and single reflections only, and D3 includes up to three reflections and no diffraction. Diffuse scattering is not simulated. The main parameters are listed in Table~\ref{tab:simulation}.

\begin{table}[t]\centering\caption{Simulation Parameters}\label{tab:simulation}\scriptsize\setlength{\tabcolsep}{5pt}
\begin{tabular}{p{0.36\columnwidth}p{0.56\columnwidth}}\toprule
Carrier frequency, wavelength & $3.5$~GHz, $8.6$~cm\\
Array & $4\times4\times2$ uniform cubic array, half-wavelength spacing ($N=32$)\\
Beams $Q$ & $128$ azimuths $\times$ $32$ uniform sine-elevations\\
Number of distinct element-position differences $N_{\rm d}$ & $147$\\
Indoor region, voxels & $12\times8\times3.2$~m$^3$, $986$ voxels of $0.55\times0.53\times0.5$~m$^3$\\
Outdoor region, voxels & $200\times200$~m$^2$, $3526$ voxels of $5.4\times5.4\times1$~m$^3$\\
Sample points per voxel $M$ & $16$\\
Acquisition ratio $\beta$ & $2,5,10,20\%$\\
VSA candidates & $K\in\{5,8,12\}$, $J\in\{12,24\}$, $600$ Adam steps\\
\bottomrule
\end{tabular}\end{table}

For each Tx position and acquisition ratio $\beta$, we draw three acquired sets uniformly at random from the voxels. In all cases, $20\%$ of the acquired voxels form $\calV$, on which every method selects its structure and parameters.

The benchmarks use the same acquired labels as the VSA. Benchmarks~1--3 are Kriging~\cite{rasmussen2006gaussian}, IDW, and RBF interpolation of the labels. Their settings are selected on $\calV$, including the linear or logarithmic scale of Kriging. Benchmark~4 is WRF-GS-A, which adapts the Gaussian-splatting radiance field in~\cite{wen2025wrfgs,wen2025wrfgsplus} to the voxel-averaged APS with $16384$ Gaussians and $3\times10^4$ training steps. It is evaluated at $\beta=5\%$. For the VSA, each patch has at least $T_{\min}=12$ fitting voxels, matching pursuit extracts up to four directions per voxel, and the weights in \eqref{eq:score} are $c_G=0.005$ and $c_0=0.05$.

\subsection{Performance Metrics}\label{sec:metrics}
Let $\calU_+=\{i\in\calU:G_i>0\}$ denote the positive-gain unacquired voxels. We use the following metrics to evaluate APS prediction and beam selection.

\textit{APS structural similarity:}
The main metric is SSIM$_{\rm dB}$, computed from the true and predicted APS images in \eqref{eq:aps-image} using the same true peak-power reference. The images use $d_{\min}=-40$~dB and $d_{\max}=20$~dB and have $32\times128$ elevation--azimuth pixels. The mean structural similarity is given by
\begin{equation}
 {\rm SSIM}_{\rm dB}=\frac1{|\calU_+|}\sum_{i\in\calU_+}\operatorname{SSIM}\big(\mathcal I_i(\vct p_i),\mathcal I_i(\widehat{\vct p}_i)\big),
 \label{eq:metric-ssim}
\end{equation}
where $\operatorname{SSIM}(\cdot,\cdot)$ averages local comparisons of the image means, variances, and covariance~\cite{wang2004ssim}. A larger value indicates greater similarity between the angular power distributions.

\textit{APS energy error:}
To measure the aggregate error in the linear APS powers, we use the normalized mean-square error (NMSE) in dB,
\begin{equation}
 {\rm NMSE}_{\rm E}=10\log_{10}\frac{\sum_{i\in\calU}\|\widehat{\vct p}_i-\vct p_i\|^2}{\sum_{i\in\calU}\|\vct p_i\|^2}.
 \label{eq:metric-nmse}
\end{equation}
The sums include zero-gain voxels, so predicted power at these voxels also contributes to the error.

\textit{Beam loss and hit rates:}
Let $q_i^\star=\arg\max_q[\vct p_i]_q$ and $\widehat q_i=\arg\max_q[\widehat{\vct p}_i]_q$ denote the true best beam and the beam selected from the predicted APS, respectively. With a small positive power floor $\varepsilon$, the mean beam loss (BL) in dB is given by
\begin{equation}
 {\rm BL}=\frac{10}{|\calU_+|}\sum_{i\in\calU_+}\log_{10}\frac{\max\{[\vct p_i]_{q_i^\star},\varepsilon\}}{\max\{[\vct p_i]_{\widehat q_i},\varepsilon\}}.
 \label{eq:metric-beam-loss}
\end{equation}
Thus, BL measures the loss in true received power due to beam selection from the predicted APS. The top-1 hit rate is the fraction of voxels in $\calU_+$ with $\widehat q_i=q_i^\star$. The top-3 hit rate is the fraction for which $q_i^\star$ is among the three beams with the largest predicted powers. Ties are resolved by the beam scan order, and hit rates are reported as percentages.

These metrics are computed for each acquired set and then averaged over the acquired sets, with the sample standard deviation where indicated.

For complexity, we report the VSA parameter count in \eqref{eq:params}, deployed model size, fitting time, and prediction time per voxel. The deployed size counts the files needed for prediction, excluding the coordinates and code shared by all methods.

\subsection{Accuracy Versus Acquisition Ratio}
\begin{figure*}[t]\centering
\includegraphics[width=7.0in]{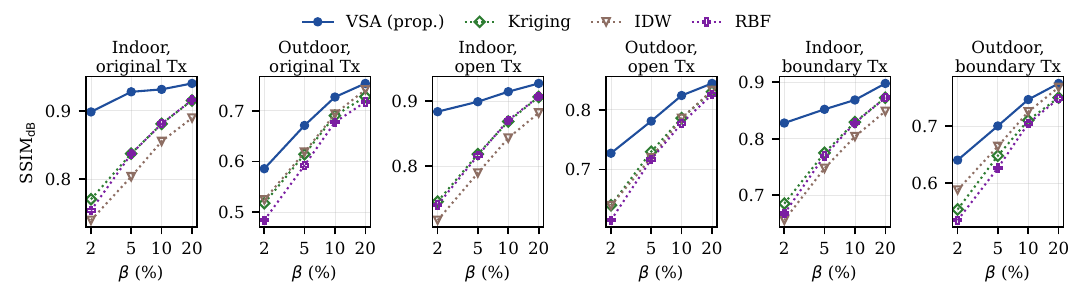}
\caption{SSIM$_{\rm dB}$ versus acquisition ratio, averaged over all positive-gain unacquired voxels. WRF-GS-A is evaluated only at $\beta=5\%$ and included in Table~\ref{tab:main}.}
\label{fig:budget}
\end{figure*}
\begin{table*}[t]\centering\scriptsize\setlength{\tabcolsep}{2.2pt}
\caption{Results at $\beta=5\%$ (mean $\pm$ sample standard deviation over three acquired sets). The best means are in bold for each column and Tx.}
\label{tab:main}
\begin{tabular}{lcccccc}
\toprule
 & \multicolumn{3}{c}{Indoor} & \multicolumn{3}{c}{Outdoor}\\
\cmidrule(lr){2-4}\cmidrule(lr){5-7}
Method & SSIM$_{\rm dB}$ & NMSE (dB) & BL (dB) & SSIM$_{\rm dB}$ & NMSE (dB) & BL (dB)\\
\midrule
\multicolumn{7}{l}{\emph{Original Tx}}\\
VSA (prop.) & \textbf{0.927$\pm$0.007} & \textbf{-11.56$\pm$1.08} & \textbf{0.16$\pm$0.03} & \textbf{0.671$\pm$0.011} & \textbf{-3.30$\pm$10.25} & \textbf{3.81$\pm$0.45}\\
Kriging & 0.837$\pm$0.013 & -3.03$\pm$0.64 & 0.77$\pm$0.13 & 0.614$\pm$0.013 & -1.04$\pm$0.58 & 4.04$\pm$0.34\\
IDW & 0.804$\pm$0.017 & -2.61$\pm$0.38 & 1.19$\pm$0.27 & 0.618$\pm$0.008 & 1.68$\pm$2.84 & 5.36$\pm$0.13\\
RBF & 0.837$\pm$0.012 & -2.29$\pm$0.76 & 0.69$\pm$0.02 & 0.592$\pm$0.017 & -0.93$\pm$0.37 & 4.52$\pm$0.41\\
WRF-GS-A & 0.872$\pm$0.011 & -7.29$\pm$0.72 & 0.39$\pm$0.13 & 0.575$\pm$0.038 & -1.77$\pm$1.05 & 4.55$\pm$0.50\\
\midrule
\multicolumn{7}{l}{\emph{Open Tx}}\\
VSA (prop.) & \textbf{0.899$\pm$0.007} & \textbf{-8.01$\pm$1.49} & \textbf{0.41$\pm$0.10} & \textbf{0.781$\pm$0.004} & \textbf{-15.10$\pm$4.83} & \textbf{1.66$\pm$0.45}\\
Kriging & 0.818$\pm$0.008 & -4.08$\pm$0.24 & 0.71$\pm$0.12 & 0.730$\pm$0.004 & -0.63$\pm$0.53 & 2.29$\pm$0.34\\
IDW & 0.789$\pm$0.006 & -2.80$\pm$1.00 & 1.12$\pm$0.31 & 0.720$\pm$0.016 & -0.60$\pm$0.31 & 3.07$\pm$0.62\\
RBF & 0.816$\pm$0.008 & -4.22$\pm$0.28 & 0.75$\pm$0.04 & 0.717$\pm$0.005 & -0.30$\pm$0.59 & 2.53$\pm$0.25\\
WRF-GS-A & 0.821$\pm$0.011 & -7.02$\pm$0.32 & \textbf{0.41$\pm$0.10} & 0.702$\pm$0.041 & -0.77$\pm$0.55 & 2.44$\pm$0.20\\
\midrule
\multicolumn{7}{l}{\emph{Boundary Tx}}\\
VSA (prop.) & \textbf{0.852$\pm$0.009} & -0.99$\pm$1.47 & \textbf{0.72$\pm$0.11} & \textbf{0.700$\pm$0.015} & \textbf{-2.72$\pm$5.92} & \textbf{3.31$\pm$0.26}\\
Kriging & 0.775$\pm$0.013 & -1.97$\pm$0.61 & 1.16$\pm$0.18 & 0.648$\pm$0.009 & -1.11$\pm$0.92 & 3.48$\pm$0.47\\
IDW & 0.748$\pm$0.008 & -1.99$\pm$0.16 & 1.43$\pm$0.25 & 0.664$\pm$0.013 & -0.25$\pm$1.57 & 4.39$\pm$0.11\\
RBF & 0.770$\pm$0.009 & 1.15$\pm$2.48 & 1.18$\pm$0.10 & 0.626$\pm$0.011 & -1.00$\pm$0.30 & 4.31$\pm$0.85\\
WRF-GS-A & 0.729$\pm$0.019 & \textbf{-3.46$\pm$0.86} & 1.30$\pm$0.07 & 0.504$\pm$0.053 & -0.07$\pm$0.07 & 4.59$\pm$0.48\\
\bottomrule
\end{tabular}
\end{table*}

We first evaluate the APS accuracy versus the acquisition ratio. It is observed from Fig.~\ref{fig:budget} that the VSA achieves higher SSIM$_{\rm dB}$ than the interpolation benchmarks for all Tx positions and acquisition ratios, with the largest gains at low acquisition ratios. For example, the VSA attains SSIM$_{\rm dB}$ of 0.898 indoors and 0.586 outdoors for the original Tx at $\beta=2\%$, while Kriging attains 0.771 and 0.517, respectively. This is because the VS geometry in \eqref{eq:signature} predicts how the AoAs change at the unacquired voxels, while interpolation relies on nearby measurements, which become scarce as $\beta$ decreases. Since the VS locations are shared by all voxels in a patch and the coefficients are extended along the rays, each acquired voxel informs the prediction over a large part of the patch rather than only its neighborhood. As a result, the VSA at $\beta=2\%$ already outperforms Kriging at $\beta=5\%$ indoors for all three Tx positions.

Table~\ref{tab:main} further compares all methods at $\beta=5\%$, including WRF-GS-A. WRF-GS-A outperforms interpolation indoors for the original Tx and is comparable to it for the open Tx. However, it is less accurate than the VSA in all cases. This is because radiance fields are typically trained with thousands of measured positions~\cite{zhao2023nerf2,wen2025wrfgs}, whereas only $5\%$ of the voxels are acquired here. The VSA also achieves lower energy NMSE in all cases except the indoor boundary Tx.

\subsection{Beam Selection and Measurement Savings}
\begin{figure*}[t]\centering
\includegraphics[width=0.8\textwidth]{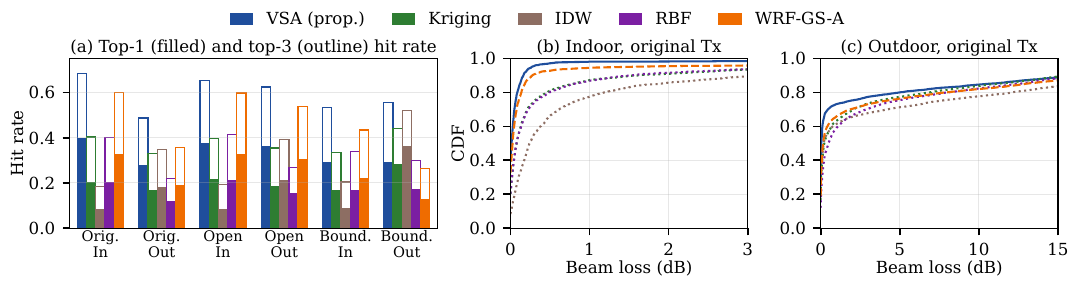}
\caption{Beam selection at $\beta=5\%$. (a) Probability that the true best beam is the top-1 (filled) or among the top-3 (outline) predicted beams. (b) Indoor and (c) outdoor beam-loss CDFs for the original Tx.}
\label{fig:beam}
\end{figure*}
Next, we examine whether the predicted APS supports beam selection. It is observed from Fig.~\ref{fig:beam} that the VSA improves the top-1 hit rate over Kriging in most cases. For the outdoor boundary Tx, IDW achieves a higher top-1 rate, while the VSA achieves a higher top-3 rate. Moreover, the beam-loss CDFs of the VSA concentrate near zero, consistent with its lower mean BL than the interpolation benchmarks in Table~\ref{tab:main}. This is attributed to the unit responses in \eqref{eq:signature}, which map the estimated VS directions to the scanned beams through the known array.

Then, we evaluate the measurement savings at the same SSIM$_{\rm dB}$. For example, by interpolating the curves in Fig.~\ref{fig:budget}, we find that the VSA for the indoor original Tx reaches the SSIM$_{\rm dB}$ of Kriging at $\beta=20\%$ with 3.4\% acquisition, which corresponds to 5.9 times fewer measurements.

\subsection{Physical Interpretation}
\begin{figure}[t]\centering
\leavevmode\vbox{\offinterlineskip
\hbox{\includegraphics[width=0.8\columnwidth,trim=0 145bp 0 2bp,clip]{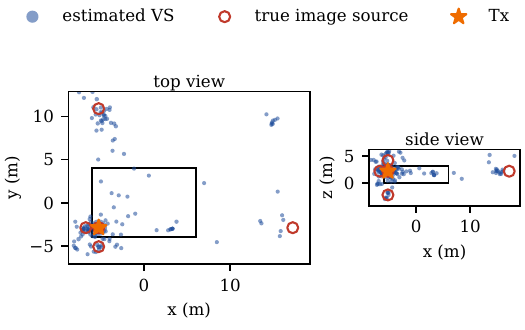}}\vskip1pt
\hbox{\includegraphics[width=0.8\columnwidth,trim=0 4bp 0 34bp,clip]{figures/fig_vs.pdf}}}
\caption{Estimated indoor VS locations and first-order image sources for the original Tx at $\beta=5\%$. The marker area increases with the summed normalized voxel coefficients of each VS.}
\label{fig:vs}
\end{figure}
\begin{figure}[t]\centering
\includegraphics[width=0.8\columnwidth]{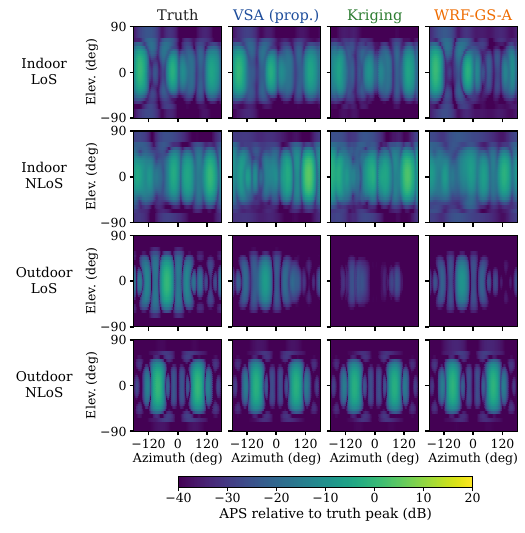}
\caption{APS of an LoS and an NLoS unacquired voxel in each scene for the original Tx at $\beta=5\%$, in dB relative to the largest true beam power of each voxel.}
\label{fig:aps}
\end{figure}

We next examine whether the estimated VSs are physically meaningful. Fig.~\ref{fig:vs} shows the estimated indoor VSs for the original Tx together with the first-order image sources. It is observed that most first-order image sources have an estimated VS nearby, although the scene geometry is not used in the estimation. This indicates that the estimated VSs are close to the physical image sources. Hence, the VSA captures the dominant propagation paths in the scene well. Fig.~\ref{fig:aps} further compares the true APS with the predictions of the VSA, Kriging, and WRF-GS-A at the selected unacquired voxels. It is observed that the VSA reproduces the main peaks of the true APS at both LoS and NLoS voxels, whereas Kriging blurs the peaks at the indoor NLoS voxel and misses most of them at the outdoor LoS voxel.

\subsection{Accuracy Versus Complexity}
\begin{figure}[t]\centering
\includegraphics[width=0.8\columnwidth]{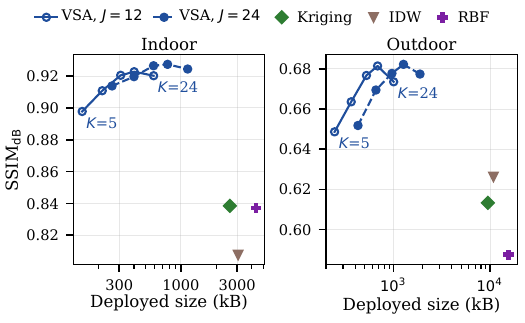}
\caption{SSIM$_{\rm dB}$ versus deployed size for all VSA candidate structures and the interpolation benchmarks in the supplementary study with the original Tx at $\beta=5\%$.}
\label{fig:pareto}
\end{figure}

To examine the trade-off between accuracy and complexity, we conduct a supplementary study for the original Tx at $\beta=5\%$ with three new acquired sets and the extended candidate set $K\in\{5,8,12,16,24\}$ and $J\in\{12,24\}$. Fig.~\ref{fig:pareto} shows SSIM$_{\rm dB}$ versus the deployed size. It is observed that the VSA forms the Pareto front, where no other method is both smaller and more accurate. The smallest VSA already outperforms the interpolation benchmarks with a small fraction of their size. For example, the smallest indoor VSA with $K=5$ and $J=12$ occupies about $145$~kilobytes (kB) and attains an SSIM$_{\rm dB}$ of $0.898$, whereas Kriging occupies about $2.6$~megabytes (MB) and attains $0.839$. This is because the VSA stores $K$ coefficients per fitting voxel in each patch and a few VS parameters, whereas interpolation stores all $Q=4096$ beam powers of each acquired voxel, as discussed in Section~\ref{sec:params}. As $K$ increases, the size grows linearly as in \eqref{eq:params}, while the accuracy gain diminishes. This indicates that a few VSs per patch suffice to capture the dominant image sources, which is consistent with Fig.~\ref{fig:vs}. WRF-GS-A is not shown in Fig.~\ref{fig:pareto}. It has the largest size and the lowest outdoor accuracy among these methods.

For the main experiment with the original Tx at $\beta=5\%$, the selected indoor VSA has 6694 parameters and requires 0.67~ms per voxel for prediction, averaged over the three acquired sets. One WRF-GS-A fit takes about 1417~s indoors, compared with 93~s for one VSA structure and 614~s for the whole search over all structures. The whole-map prediction takes 17.5~s for WRF-GS-A and 0.7~s for the VSA.

\subsection{Effect of Propagation Mechanisms}
\begin{table}[t]\centering\scriptsize\setlength{\tabcolsep}{4pt}
\caption{SSIM$_{\rm dB}$ at $\beta=5\%$ for the original Tx on the D1, D3, and D3D data sets.}
\label{tab:mech}
\begin{tabular}{lcccccc}
\toprule
 & \multicolumn{3}{c}{Indoor} & \multicolumn{3}{c}{Outdoor}\\
\cmidrule(lr){2-4}\cmidrule(lr){5-7}
Method & D1 & D3 & D3D & D1 & D3 & D3D\\
\midrule
VSA (prop.) & 0.920 & 0.918 & 0.927 & 0.799 & 0.737 & 0.671\\
Kriging & 0.809 & 0.847 & 0.837 & 0.631 & 0.660 & 0.614\\
IDW & 0.776 & 0.818 & 0.804 & 0.663 & 0.675 & 0.618\\
\bottomrule
\end{tabular}
\end{table}

Table~\ref{tab:mech} evaluates the effect of the propagation mechanisms for the original Tx. Indoors, the SSIM$_{\rm dB}$ of each method changes little across the three data sets. Outdoors, the SSIM$_{\rm dB}$ of all methods decreases from D1 to D3D. This is because higher-order reflections add image sources whose last mirror planes cannot be determined from the VSs alone, and diffraction introduces interaction points that move with the receiver, which make the APS harder to predict from sparse measurements. Nevertheless, the VSA achieves the highest SSIM$_{\rm dB}$ on all data sets. For example, on D3D, the VSA attains 0.671 outdoors, while Kriging and IDW attain 0.614 and 0.618, respectively.

\FloatBarrier
\section{Conclusion}\label{sec:conclusion}
In this paper, we proposed the VSA to construct angular CKMs from sparse on-site APS measurements. Based on the ray invariance of reflected paths, the VSA predicts the AoAs from a set of VSs in each local patch and extends their directional coefficients along the rays from the VSs with a mirror gate. The analysis of the angular parallax and the extension error guided the VS proposals, the inverse-distance parameterization, and the leave-one-out learning of the separate widths. Simulation results showed that the VSA achieves higher APS structural similarity than interpolation and a Gaussian-splatting radiance field, especially with limited measurements. Moreover, the VSA achieves lower beam loss than interpolation and requires much less storage. The gains are smaller in the outdoor scene, where higher-order reflections and diffraction are more significant. Future work includes modeling the last-segment blockage and validating the VSA with measured data that include diffuse scattering.

\appendices
\section{Proof of Proposition~\ref{prop:cross}}\label{app:cross}
For a fixed path pair $(\ell,\ell')$, let $\vct z_m=\vct x_{im}-\vct x_i$ denote the offset of sample point $m$, which is uniformly distributed in the voxel and independent across $m$. Since the three coordinates of $\vct z_m$ are independent, we have
\begin{align}
 \mathbb E[e^{\jmath2\pi\vct\xi_{\ell\ell'}^\T\vct z_m}]
 &=\prod_{d=1}^3\frac1{L_d^{\rm vox}}\int_{-L_d^{\rm vox}/2}^{L_d^{\rm vox}/2}e^{\jmath2\pi\xi_{\ell\ell',d}t}\,dt\nonumber\\
 &=\prod_{d=1}^3{\rm sinc}(L_d^{\rm vox}\xi_{\ell\ell',d})\triangleq\mu_\chi.
 \label{eq:chi-characteristic}
\end{align}
Thus, $\mathbb E[\chi_{i,\ell\ell'}]=\mu_\chi$. Moreover, in the second moment below, the $M$ terms with $m=m'$ equal one, and each of the $M(M-1)$ terms with $m\ne m'$ equals $|\mu_\chi|^2$ by the independence of the samples. Therefore,
\begin{align}
 \mathbb E|\chi_{i,\ell\ell'}|^2&=\frac1{M^2}\sum_{m=1}^M\sum_{m'=1}^M\mathbb E\big[e^{\jmath2\pi\vct\xi_{\ell\ell'}^\T(\vct z_m-\vct z_{m'})}\big]\nonumber\\
 &=\frac{M+M(M-1)|\mu_\chi|^2}{M^2}=|\mu_\chi|^2+\frac{1-|\mu_\chi|^2}{M},
 \label{eq:chi-second-final}
\end{align}
which completes the proof.

\section{Proof of Proposition~\ref{prop:parallax}}\label{app:parallax}
Consider the triangle with vertices $\vct x_1$, $\vct x_2$, and $\vct s$. Let $\vartheta_1$ and $\vartheta_2$ denote its interior angles at $\vct x_1$ and $\vct x_2$, respectively, so that the angle at $\vct s$ is $\vartheta=\pi-\vartheta_1-\vartheta_2$. Let $B=\|\vct x_2-\vct x_1\|$. By the law of sines, $\rho_1=B\sin\vartheta_2/\sin\vartheta$ and $\rho_2=B\sin\vartheta_1/\sin\vartheta$. Perturbing the AoA at $\vct x_2$ by $\delta$ changes $\vartheta_2$ by $\delta$ and $\vartheta$ by $-\delta$, while $\vartheta_1$ is unchanged. Thus,
\begin{equation}
 \frac{\partial\rho_1}{\partial\vartheta_2}
 =B\,\frac{\cos\vartheta_2\sin\vartheta+\sin\vartheta_2\cos\vartheta}{\sin^2\vartheta}
 =\frac{B\sin\vartheta_1}{\sin^2\vartheta}
 =\frac{\rho_2}{\sin\vartheta},
 \label{eq:parallax-derivative}
\end{equation}
where the second equality follows from $\sin(\vartheta_2+\vartheta)=\sin\vartheta_1$. Then, $\delta\rho_1=(\partial\rho_1/\partial\vartheta_2)\delta+O(\delta^2)$, and substituting $B_\perp=\rho_2\sin\vartheta$ proves \eqref{eq:parallax}.

Similarly, perturbing the AoA at $\vct x_1$ gives $\partial\rho_1/\partial\vartheta_1=\rho_1\cot\vartheta$. Thus, the variance of $\rho_1$ is $\sigma_a^2(\rho_2^2/\sin^2\vartheta+\rho_1^2\cot^2\vartheta)$ to the first order, if the AoA errors at both locations are independent with variance $\sigma_a^2$. For $\rho_1\approx\rho_2\approx\rho$ and small $\vartheta$, its standard deviation becomes $\sqrt2\rho^2\sigma_a/B_\perp$. Moreover, $\delta(1/\rho_1)=-\delta\rho_1/\rho_1^2+O((\delta\rho_1)^2)$, which gives $\delta(1/\rho_1)\approx-\delta/B_\perp$ for $\rho_1\approx\rho_2$.

\section{Proof of Proposition~\ref{prop:transport}}\label{app:transport}
We use the ideal coefficient $\alpha^\star$ and the Lipschitz condition defined in Section~\ref{sec:transporterror}. Since the weights are nonnegative and sum to one, substituting $\alpha_r=\alpha^\star(\vct x_r)+n_r$ gives
\begin{equation}
 |\alpha(\vct x)-\alpha^\star(\vct x)|
 \le\sum_r\omega_r|\alpha^\star(\vct x_r)-\alpha^\star(\vct x)|+\Big|\sum_r\omega_rn_r\Big|.
 \label{eq:extension-decomposition}
\end{equation}
For the second term, we have
\begin{equation}
 \mathbb E\Big|\sum_r\omega_rn_r\Big|
 \le\Big(\mathbb E\Big|\sum_r\omega_rn_r\Big|^2\Big)^{1/2}
 \le\sigma_n\Big(\sum_r\omega_r^2\Big)^{1/2},
 \label{eq:anchor-noise}
\end{equation}
where the second inequality holds since the weights do not depend on the errors and the errors are independent with zero mean.

Let $N_{\rm eff}=1/\sum_r\omega_r^2$ denote the effective number of averaged fitting voxels. The noise term in \eqref{eq:transporterror} equals $\sigma_n/\sqrt{N_{\rm eff}}$ and decreases as $N_{\rm eff}$ increases.

For the first term, consider $r\notin\mathcal B$. Both $\vct x$ and $\vct x_r$ lie in $\mathcal H$ and have the same blockage indicator, and their directions are not separated by an edge curve. Thus, the Lipschitz condition gives
\begin{equation}
 |\alpha^\star(\vct x_r)-\alpha^\star(\vct x)|
 \le|\tilde\gamma(\vct e(\vct x_r))-\tilde\gamma(\vct e(\vct x))|\le L\vartheta_r.
 \label{eq:angular-bias}
\end{equation}
For $r\in\mathcal B$, both ideal coefficients lie in $[0,\bar\alpha]$, so their difference is at most $\bar\alpha$. Splitting the first term over these two groups and taking the expectation proves \eqref{eq:transporterror}.

Next, let $\vct\Delta=\vct x-\vct x_r$, so that $\vct x-\vct s=(\bar{\vct x}_r-\vct s)+\vct\Delta/2$ and $\vct x_r-\vct s=(\bar{\vct x}_r-\vct s)-\vct\Delta/2$. Then,
\begin{equation}
 (\vct x-\vct s)\times(\vct x_r-\vct s)=-(\bar{\vct x}_r-\vct s)\times\vct\Delta=-\|\bar{\vct x}_r-\vct s\|\,\vct d_{jkr}(\vct x)\times\vct\Delta,
 \label{eq:angle-cross-product}
\end{equation}
where $\vct d_{jkr}(\vct x)=(\bar{\vct x}_r-\vct s)/\|\bar{\vct x}_r-\vct s\|$ is the midpoint direction in \eqref{eq:rayframe}. By \eqref{eq:rayframe}, $\|\vct d_{jkr}(\vct x)\times\vct\Delta\|=\Delta_{\perp,r}$. Since $\sin\vartheta_r=\|(\vct x-\vct s)\times(\vct x_r-\vct s)\|/(\|\vct x-\vct s\|\,\|\vct x_r-\vct s\|)$, we obtain \eqref{eq:angle}.


\begin{thebibliography}{55}
\fontsize{8}{8}\selectfont
\bibitem{zeng2021toward} Y. Zeng and X. Xu, ``Toward environment-aware {6G} communications via channel knowledge map,'' \emph{IEEE Wireless Commun.}, vol. 28, no. 3, pp. 84--91, Jun. 2021.
\bibitem{zeng2024tutorial} Y. Zeng, J. Chen, J. Xu, D. Wu, X. Xu, S. Jin, X. Gao, D. Gesbert, S. Cui, and R. Zhang, ``A tutorial on environment-aware communications via channel knowledge map for {6G},'' \emph{IEEE Commun. Surveys Tuts.}, vol. 26, no. 3, pp. 1478--1519, 3rd Quart., 2024.
\bibitem{ren2026construction} Z. Ren, J. Zhou, J. Xu, L. Qiu, Y. Zeng, H. Hu, J. Zhang, and R. Zhang, ``Channel knowledge map construction: Recent advances and open challenges,'' \emph{IEEE Wireless Commun.}, early access, May 2026, doi: 10.1109/MWC.2026.3668205.
\bibitem{bi2019engineering} S. Bi, J. Lyu, Z. Ding, and R. Zhang, ``Engineering radio maps for wireless resource management,'' \emph{IEEE Wireless Commun.}, vol. 26, no. 2, pp. 133--141, Apr. 2019.
\bibitem{zhang2021radiomap} S. Zhang and R. Zhang, ``Radio map-based {3D} path planning for cellular-connected {UAV},'' \emph{IEEE Trans. Wireless Commun.}, vol. 20, no. 3, pp. 1975--1989, Mar. 2021.
\bibitem{li2024predictive} B. Li and J. Chen, ``Radio map-assisted approach for interference-aware predictive {UAV} communications,'' \emph{IEEE Trans. Wireless Commun.}, vol. 23, no. 11, pp. 16725--16741, Nov. 2024.
\bibitem{romero2024aerial} D. Romero, P. Q. Viet, and R. Shrestha, ``Aerial base station placement via propagation radio maps,'' \emph{IEEE Trans. Commun.}, vol. 72, no. 9, pp. 5349--5364, Sep. 2024.
\bibitem{wu2021beam} D. Wu, Y. Zeng, S. Jin, and R. Zhang, ``Environment-aware and training-free beam alignment for mmWave massive {MIMO} via channel knowledge map,'' in \emph{Proc. IEEE ICC Workshops}, Montreal, QC, Canada, Jun. 2021, pp. 1--7.
\bibitem{wu2022hybrid} D. Wu, Y. Zeng, S. Jin, and R. Zhang, ``Environment-aware hybrid beamforming by leveraging channel knowledge map,'' \emph{IEEE Trans. Wireless Commun.}, vol. 23, no. 5, pp. 4990--5005, May 2024.
\bibitem{dai2024prototype} Z. Dai, D. Wu, Z. Dong, K. Li, D. Ding, S. Wang, and Y. Zeng, ``Prototyping and experimental results for environment-aware millimeter wave beam alignment via channel knowledge map,'' \emph{IEEE Trans. Veh. Technol.}, vol. 73, no. 11, pp. 16805--16816, Nov. 2024.
\bibitem{guo2025neural} K. Guo, Y. Zhong, X. Tong, J. Lyu, and R. Zhang, ``Neural beam field for spatial beam {RSRP} prediction,'' Aug. 2025, arXiv:2508.06956.
\bibitem{wang2026radiodiff} X. Wang, J. Huang, and N. Cheng, ``{RadioDiff-v2}: Generative angular radio maps for multi-beam selection and localization,'' Jul. 2026, arXiv:2607.08045.
\bibitem{yan2026movable} G. Yan, L. Zhu, W. Ma, and R. Zhang, ``Slow movable antenna system design based on cell-specific long-term angular power spectrum,'' May 2026, arXiv:2605.12192.
\bibitem{rasmussen2006gaussian} C. E. Rasmussen and C. K. I. Williams, \emph{Gaussian Processes for Machine Learning}. Cambridge, MA, USA: MIT Press, 2006.
\bibitem{romero2022radiomap} D. Romero and S.-J. Kim, ``Radio map estimation: A data-driven approach to spectrum cartography,'' \emph{IEEE Signal Process. Mag.}, vol. 39, no. 6, pp. 53--72, Nov. 2022.
\bibitem{chouvardas2016coverage} S. Chouvardas, S. Valentin, M. Draief, and M. Leconte, ``A method to reconstruct coverage loss maps based on matrix completion and adaptive sampling,'' in \emph{Proc. IEEE ICASSP}, Shanghai, China, Mar. 2016, pp. 6390--6394.
\bibitem{sun2022propagation} H. Sun and J. Chen, ``Propagation map reconstruction via interpolation assisted matrix completion,'' \emph{IEEE Trans. Signal Process.}, vol. 70, pp. 6154--6169, Dec. 2022.
\bibitem{yun2015raytracing} Z. Yun and M. F. Iskander, ``Ray tracing for radio propagation modeling: Principles and applications,'' \emph{IEEE Access}, vol. 3, pp. 1089--1100, Jul. 2015.
\bibitem{zhang2024raytracing} J. Zhang, J. Lin, P. Tang, W. Fan, Z. Yuan, X. Liu, H. Xu, Y. Lyu, L. Tian, and P. Zhang, ``Deterministic ray tracing: A promising approach to {THz} channel modeling in {6G} deployment scenarios,'' \emph{IEEE Commun. Mag.}, vol. 62, no. 2, pp. 48--54, Feb. 2024.
\bibitem{hoydis2023sionna} J. Hoydis, F. A. Aoudia, S. Cammerer, M. Nimier-David, N. Binder, G. Marcus, and A. Keller, ``{Sionna RT}: Differentiable ray tracing for radio propagation modeling,'' in \emph{Proc. IEEE GLOBECOM Workshops}, Kuala Lumpur, Malaysia, Dec. 2023, pp. 317--321.
\bibitem{ying2026sparc} M. Ying, G. Qian, X. Wang, X. Liu, I. S. Gupte, P. Ma, D. Shakya, and T. S. Rappaport, ``{SPARC}: Sparse path-aware residual calibrator for wireless ray tracing at upper mid-band,'' Sep. 2026, arXiv:2609.06077.
\bibitem{liu2023semantics} W. Liu and J. Chen, ``{UAV}-aided radio map construction exploiting environment semantics,'' \emph{IEEE Trans. Wireless Commun.}, vol. 22, no. 9, pp. 6341--6355, Sep. 2023.
\bibitem{zhu2026material} X. Zhu, Z. Dong, Y. Zeng, and C.-X. Wang, ``A material-aware channel model for efficient {CKM} generation via environment reconstruction,'' Sep. 2026, arXiv:2609.08859.
\bibitem{shrestha2022deep} S. Shrestha, X. Fu, and M. Hong, ``Deep spectrum cartography: Completing radio map tensors using learned neural models,'' \emph{IEEE Trans. Signal Process.}, vol. 70, pp. 1170--1184, Jan. 2022.
\bibitem{levie2021radiounet} R. Levie, \c{C}. Yapar, G. Kutyniok, and G. Caire, ``{RadioUNet}: Fast radio map estimation with convolutional neural networks,'' \emph{IEEE Trans. Wireless Commun.}, vol. 20, no. 6, pp. 4001--4015, Jun. 2021.
\bibitem{teganya2022deep} Y. Teganya and D. Romero, ``Deep completion autoencoders for radio map estimation,'' \emph{IEEE Trans. Wireless Commun.}, vol. 21, no. 3, pp. 1710--1724, Mar. 2022.
\bibitem{wang2025radiodiff} X. Wang, K. Tao, N. Cheng, Z. Yin, Z. Li, Y. Zhang, and X. Shen, ``{RadioDiff}: An effective generative diffusion model for sampling-free dynamic radio map construction,'' \emph{IEEE Trans. Cogn. Commun. Netw.}, vol. 11, no. 2, pp. 738--750, Apr. 2025, doi: 10.1109/TCCN.2024.3504489.
\bibitem{fu2025ckmdiff} S. Fu, Y. Zeng, Z. Wu, D. Wu, J. Xu, S. Jin, C.-X. Wang, and X. Gao, ``{CKMDiff}: A generative diffusion model for {CKM} construction via inverse problems with learned priors,'' \emph{npj Wireless Technol.}, vol. 2, Art. no. 35, Jul. 2026.
\bibitem{zhao2026beamckmdiff} L. Zhao, Y. Wang, X. Wang, Z. Fei, and Y. Zeng, ``{BeamCKMDiff}: Beam-aware channel knowledge map construction via diffusion transformer,'' in \emph{Proc. IEEE INFOCOM}, Tokyo, Japan, May 2026, doi: 10.1109/INFOCOM59046.2026.11571730.
\bibitem{chen2026correlation} Z. Chen, S. Fu, Y. Zeng, X. Xu, and Z. Wei, ``{CKM} beyond channel gain: Spatial correlation map construction with deep learning,'' in \emph{Proc. IEEE Wireless Commun. Netw. Conf. (WCNC)}, Kuala Lumpur, Malaysia, Apr. 2026, pp. 1--6.
\bibitem{zhao2023nerf2} X. Zhao, Z. An, Q. Pan, and L. Yang, ``{NeRF2}: Neural radio-frequency radiance fields,'' in \emph{Proc. ACM MobiCom}, Madrid, Spain, Oct. 2023, Art. no. 27, pp. 1--15.
\bibitem{lu2024newrf} H. Lu, C. Vattheuer, B. Mirzasoleiman, and O. Abari, ``{NeWRF}: A deep learning framework for wireless radiation field reconstruction and channel prediction,'' in \emph{Proc. Int. Conf. Mach. Learn. (ICML)}, Vienna, Austria, Jul. 2024, pp. 33147--33159.
\bibitem{zhou2026f4ckm} K. Zhou, G. Zhang, H. Li, Y. Cai, S. Liu, and G. Yu, ``{F$^4$-CKM}: Learning channel knowledge map with radio frequency radiance field rendering,'' Jan. 2026, arXiv:2601.03601.
\bibitem{wen2025wrfgs} C. Wen, J. Tong, Y. Hu, Z. Lin, and J. Zhang, ``{WRF-GS}: Wireless radiation field reconstruction with {3D} Gaussian splatting,'' in \emph{Proc. IEEE INFOCOM}, London, U.K., May 2025, pp. 1--10.
\bibitem{wen2025wrfgsplus} C. Wen, J. Tong, Y. Hu, Z. Lin, and J. Zhang, ``Neural representation for wireless radiation field reconstruction: A {3D} Gaussian splatting approach,'' \emph{IEEE Trans. Wireless Commun.}, early access, Nov. 2025, doi: 10.1109/TWC.2025.3631663.
\bibitem{liu2025swiftwrf} M. Liu, C. Zhang, Q. Yang, Y. Cao, Y. Xu, Y. Xu, S. Sun, M. Dai, and Y. Guan, ``Deformable {2D} Gaussian splatting for efficient wireless radiance field rendering,'' \emph{IEEE Trans. Vis. Comput. Graphics}, early access, 2026, doi: 10.1109/TVCG.2026.3681115.
\bibitem{zhou2025biwgs} J. Zhou, C. Hu, G. Wu, Z. Ren, H. Hu, J. Zhang, R. Zhang, and J. Xu, ``{6D} channel knowledge map construction via bidirectional wireless Gaussian splatting,'' Oct. 2025, arXiv:2510.26166.
\bibitem{chen2026dynamic} Y. Chen, Y. Guo, J. Zhou, J. Xu, and R. Zhang, ``Construction and dynamic update of channel gain maps via {3D} Gaussian splatting,'' Jul. 2026, arXiv:2607.21099.
\bibitem{yang2026rxgs} K. Yang and M. Srivastava, ``{RxGS}: Receiver-generalizable {3D} Gaussian splatting for radio-frequency data synthesis,'' in \emph{Proc. Adv. Neural Inf. Process. Syst. (NeurIPS)}, 2026, to appear.
\bibitem{bjorndahl2026propsplat} W. Bjorndahl, M. P. Singh, F. Nouri, and J. Camp, ``{PropSplat}: Map-free {RF} field reconstruction via {3D} Gaussian propagation splatting,'' in \emph{Proc. IEEE Int. Symp. Spectrum Innov. (DySPAN)}, Washington, DC, USA, May 2026, pp. 217--224.
\bibitem{sun2025scatterer} H. Sun, L. Zhu, and R. Zhang, ``Channel gain map estimation for wireless networks based on scatterer model,'' \emph{IEEE Trans. Wireless Commun.}, vol. 24, no. 8, pp. 7012--7028, Aug. 2025.
\bibitem{sun2026channel} H. Sun, L. Zhu, J. Xu, and R. Zhang, ``Channel gain map estimation based on {3-D} virtual scatterer model,'' \emph{IEEE Trans. Wireless Commun.}, vol. 25, pp. 15741--15757, Apr. 2026.
\bibitem{leitinger2015evaluation} E. Leitinger, P. Meissner, C. R\"udisser, G. Dumphart, and K. Witrisal, ``Evaluation of position-related information in multipath components for indoor positioning,'' \emph{IEEE J. Sel. Areas Commun.}, vol. 33, no. 11, pp. 2313--2328, Nov. 2015.
\bibitem{witrisal2016high} K. Witrisal, P. Meissner, E. Leitinger, Y. Shen, C. Gustafson, F. Tufvesson, K. Haneda, D. Dardari, A. F. Molisch, A. Conti, and M. Z. Win, ``High-accuracy localization for assisted living: 5G systems will turn multipath channels from foe to friend,'' \emph{IEEE Signal Process. Mag.}, vol. 33, no. 2, pp. 59--70, Mar. 2016.
\bibitem{leitinger2019bp} E. Leitinger, F. Meyer, F. Hlawatsch, K. Witrisal, F. Tufvesson, and M. Z. Win, ``A belief propagation algorithm for multipath-based SLAM,'' \emph{IEEE Trans. Wireless Commun.}, vol. 18, no. 12, pp. 5613--5629, Dec. 2019.
\bibitem{hoctor1990coarray} R. T. Hoctor and S. A. Kassam, ``The unifying role of the coarray in aperture synthesis for coherent and incoherent imaging,'' \emph{Proc. IEEE}, vol. 78, no. 4, pp. 735--752, Apr. 1990.
\bibitem{pal2010nested} P. Pal and P. P. Vaidyanathan, ``Nested arrays: A novel approach to array processing with enhanced degrees of freedom,'' \emph{IEEE Trans. Signal Process.}, vol. 58, no. 8, pp. 4167--4181, Aug. 2010.
\bibitem{allen1979image} J. B. Allen and D. A. Berkley, ``Image method for efficiently simulating small-room acoustics,'' \emph{J. Acoust. Soc. Am.}, vol. 65, no. 4, pp. 943--950, Apr. 1979.
\bibitem{wendland1995compact} H. Wendland, ``Piecewise polynomial, positive definite and compactly supported radial functions of minimal degree,'' \emph{Adv. Comput. Math.}, vol. 4, no. 1, pp. 389--396, Dec. 1995.
\bibitem{babuska1997pou} I. Babu\v{s}ka and J. M. Melenk, ``The partition of unity method,'' \emph{Int. J. Numer. Methods Eng.}, vol. 40, no. 4, pp. 727--758, Feb. 1997.
\bibitem{lawson1995nnls} C. L. Lawson and R. J. Hanson, \emph{Solving Least Squares Problems}. Philadelphia, PA, USA: SIAM, 1995.
\bibitem{kingma2015adam} D. P. Kingma and J. Ba, ``Adam: A method for stochastic optimization,'' in \emph{Proc. Int. Conf. Learn. Represent. (ICLR)}, San Diego, CA, USA, May 2015.
\bibitem{wang2004ssim} Z. Wang, A. C. Bovik, H. R. Sheikh, and E. P. Simoncelli, ``Image quality assessment: From error visibility to structural similarity,'' \emph{IEEE Trans. Image Process.}, vol. 13, no. 4, pp. 600--612, Apr. 2004.
\end{thebibliography}
\end{document}